\documentclass[review,3p,authoryear]{elsarticle}

\usepackage[T1]{fontenc}
\usepackage{lmodern}
\usepackage[english]{babel}
\usepackage{amsmath}
\usepackage{empheq}
\usepackage{amsfonts}
\usepackage{amssymb}
\usepackage{graphicx}
\usepackage{array}
\usepackage{tabularx}
\usepackage{color}
\usepackage{tcolorbox}
\usepackage{siunitx}
\usepackage{lineno}
\usepackage{placeins}       

\newcommand{\ip}{{i+\frac{1}{2}}}
\newcommand{\im}{{i-\frac{1}{2}}}
\newcommand{\Q}{\mathbf{Q}}
\newcommand{\A}{\mathbf{A}}

\begin{document}

\begin{frontmatter}

\title{A hierarchical linearised Riemann solver for the shallow-water–Exner equations}  

\author[UNITN]{A. Siviglia}
\ead{annunziato.siviglia@unitn.it}
\address[UNITN]{Department of Civil, Environmental and Mechanical Engineering,  University of Trento, Italy}



\begin{abstract}
We propose a hierarchical linearised Riemann solver for the shallow-water--Exner
system of bedload morphodynamics, based on the hierarchy of hydrodynamic and
morphodynamic wave speeds. At each interface, we solve the fixed-bed shallow-water Riemann problem to select the state about which we linearise the fully coupled system. We then solve the resulting linear Riemann problem using only the eigenvalues of the linearised system. From its intermediate state, we construct the path-conservative fluctuations and evaluate them exactly in flux form, ensuring that water and sediment are conserved to machine precision. Combined with hydrostatic reconstruction, the scheme preserves the lake at rest. It accommodates general bedload closures, including threshold formulas, and reduces to the fixed-bed shallow-water solver where sediment transport vanishes. We assess the method at
first and second order in one and two space dimensions, on benchmarks spanning
subcritical, transcritical and supercritical flows, including dam breaks, erosion
of a bump and migration of a conical dune. The method gives results comparable to
those of the Dumbser--Osher--Toro (DOT) solver. On the smooth two-dimensional
benchmark, it achieves the same bed-elevation accuracy at second order with about
$40\%$ less computing time than the fastest DOT implementation tested.

\end{abstract}

\end{frontmatter}

\section{Introduction}\label{sec:intro}

Numerical morphodynamic models are used to investigate the formation of
riverbed patterns and to support river engineering and restoration
projects \citep{siviglia:2016}. In bedload-dominated rivers, spatial
variations in sediment transport cause erosion and deposition, which
in turn modify the flow. The shallow-water--Exner (SWEX) system
describes this interaction by coupling the shallow-water equations
with the Exner equation for bed evolution. A decoupled approach
advances the flow over a fixed bed and then updates the bed elevation
\citep{Cao2002,Canestrelli:2009}. This approximation is appropriate
when the feedback of bed changes on the flow is weak
\citep{devries:1965,Lyn:1987,Lyn:2002}, but can produce inaccurate
solutions in rapidly varying flows \citep{Cordier2011,kelly:2010}.
Coupled methods solve the flow and bed equations as a single system, so that the numerical scheme accounts for the interaction between hydrodynamic and morphodynamic waves.
The bed-slope term in the momentum equation gives rise to a
non-conservative product across discontinuities
\citep{Castro:2008,Canestrelli:2009}, which can be treated within
the path-conservative framework \citep{Dal_Maso:1995,Pares:2006}.
In a path-conservative finite-volume scheme, each cell interface
contributes two fluctuations, one to each adjacent cell. They combine
the flux difference and the bed-slope term, and their sum equals the
integral of the coupled Jacobian along a path in state space joining
the states on either side of the interface
\citep{Pares:2006,Castro:2008}. Godunov-type schemes compute the
fluctuations from the intermediate state of an approximate Riemann
solution at the interface \citep{Munoz:2007}.

Within this framework, the way the fluctuations are computed determines
how well the morphodynamic waves are resolved. Numerical schemes can be
classified by how much information on the eigenstructure of the coupled
system they use \citep{ToroBOOK2009, Toro:2024}. Centred
schemes need only an estimate of the largest characteristic speed
\citep{Canestrelli:2009,Canestrelli:2010}, but their numerical
diffusion, set by the fast hydrodynamic waves, also acts on the bed
elevation and smears the bed \citep{Burger:2025}. Upwind schemes reduce
this diffusion by using information on the individual characteristic
fields. Incomplete solvers use estimates of a few wave speeds:
\citet{SoaresFrazaoZech:2011} developed a coupled HLLC solver for
two-dimensional flow over an erodible bed, with wave-speed estimates
adapted to the Exner equation, and \citet{Burger:2025} combined the HLL
scheme for the flow with a polynomial viscosity matrix for the bed
equation, based on an estimate of the intermediate eigenvalue. Complete solvers resolve every characteristic field and need the full
eigenstructure of the coupled Jacobian. Roe-type solvers evaluate it
once per interface, at an average of the data
\citep{Hudson2005a,Castro:2008,murillo:2010}, while the
Dumbser--Osher--Toro (DOT) solver \citep{DumbserToro:2011JSC} evaluates
its absolute value at several quadrature points along a path in state
space. DOT has been applied to the SWEX system in one
\citep{carraro:2018DOT,Siviglia:2022} and two space dimensions
\citep{DazziFerrari:2026}, and analytical expressions for the
eigenstructure \citep{carraro:2018DOT,DazziFerrari:2026} and GPU
implementations \citep{DazziFerrari:2026} have reduced its cost. Flux
splitting offers another way to reduce the cost, by introducing
subsystems with simpler eigenstructures \citep{Toro:2012,Siviglia:2022},
whose characteristic speeds govern the numerical dissipation.

Here we develop a hierarchical linearised Riemann solver (HLRS) for the
SWEX system, based on the wave hierarchy of the equations. For weak
sediment transport away from critical flow, the two hydrodynamic waves
propagate at speeds close to those of the fixed-bed shallow-water
equations, while the morphodynamic wave propagates much more slowly
\citep{devries:1965,Lyn:2002,Carraro:2018}. At each interface, HLRS
therefore solves the fixed-bed Riemann problem between the
hydrostatically reconstructed states, for which efficient approximate
solvers are available \citep{Toro:2024}, and linearises the coupled
system at its solution sampled at $x/t=0$. Like Roe-type solvers, HLRS
linearises once per interface, but at the sampled state rather than at
an average of the data; the sampled state is the exact interface state
of the fixed-bed problem within rarefactions, including the sonic state
at transonic interfaces. The linearised problem retains the coupling
between flow and bed in subcritical, transcritical and supercritical
flows \citep{Lyn:1987,Lyn:2002,Colombini2022}. A polynomial
representation of its spectral projector, based on Newton interpolation
\citep{Higham:2008}, gives the intermediate state from the coupled
eigenvalues alone: like complete solvers, HLRS resolves every
characteristic field, but it needs neither eigenvectors nor evaluations
at several quadrature points.

As in the VFRoe scheme of \citet{Masella:1999} for conservation laws,
the fluctuations are evaluated from physical fluxes at the intermediate
state, so that water and sediment are conserved to machine precision;
the intermediate state also defines the path used to integrate the
non-conservative bed-slope term. This flux-form evaluation, used at
second order also for the predictor and the cell-internal contribution,
is not specific to HLRS: we apply it to DOT and use it to identify the
source of the front-position error reported for an earlier second-order
implementation \citep{Siviglia:2022}.
The rest of this paper is structured as follows.
 Section~\ref{sec:model} presents the governing equations and their
characteristic structure. Section~\ref{sec:burgers} illustrates the
hierarchical construction for a perturbed Burgers equation, and
Section~\ref{sec:method} develops the solver for the SWEX system.
Sections~\ref{sec:second_order} and~\ref{sec:2d} extend the scheme to
second order and to two space dimensions, respectively.
Section~\ref{sec:results} presents the numerical tests, and
Section~\ref{sec:conclusions} summarises the findings and limitations.
\section{The one-dimensional shallow-water--Exner model}\label{sec:model}

\subsection{Governing equations and bedload closure}
\label{sec:model_eqs}

We consider the one-dimensional SWEX equations
for flow over an erodible bed composed of uniform sediment transported
as bedload:
\begin{align}
& \partial_t h + \partial_x q = 0 \,, \label{eq:continuity}\\
& \partial_t q + \partial_x\left(\frac{q^2}{h} + \frac{1}{2}g h^2\right)
  + g h\,\partial_x z_b = 0 \,, \label{eq:momentum}\\
& \partial_t z_b + \partial_x q_b = 0 \,. \label{eq:exner}
\end{align}

Here $h$ is the flow depth, $q=uh$ the water discharge per unit width,
$u$ the depth-averaged velocity, $z_b$ the bed elevation and $g$ the
gravitational acceleration.
Friction is neglected in the momentum equation: it is a source term that does not
enter the interface Riemann problem, which is the subject of this work.
The bedload flux $q_b$ includes the factor $1/(1-p)$,
where $p$ is the bed porosity.

For most of the analysis we adopt the bedload formula of
\citet{Grass1981},
\begin{equation}\label{eq:grass}
q_b = A_g\,|u|^{m-1}u \,,
\end{equation}
where $A_g$ and $m>1$ are constant parameters.
The numerical method is not restricted to this closure and applies
to general bedload formulas $q_b=q_b(h,q)$, provided the resulting
system is hyperbolic.
In the numerical tests we also use the formula of
\citet{Meyer:1948}, which has a threshold for sediment motion and
depends explicitly on the depth through the bed shear stress,
\begin{equation}\label{eq:mpm}
q_b = \frac{8\sqrt{g\,(s-1)\,d^3}}{1-p}\,\left(\theta-\theta_c\right)^{3/2}\frac{u}{|u|}
\quad \text{for } \theta>\theta_c \,, \qquad q_b=0 \quad \text{otherwise} \,, \qquad
\theta=\frac{n'^2\,u^2}{(s-1)\,d\,h^{1/3}} \,,
\end{equation}
where $d$ is the grain size, $s$ the ratio of sediment to water density,
$\theta$ the Shields parameter, $\theta_c=0.047$ its critical value and
$n'$ the Manning coefficient associated with grain roughness.

\subsection{Quasi-linear form}\label{sec:model_qlin}

We separate the conservative and non-conservative parts of the system,
which will be used to evaluate the fluctuations in flux form
(Section~\ref{sec:method_fluxform}):
\begin{equation}\label{eq:sve_cons_noncons}
\partial_t \Q + \partial_x \mathbf{F}(\Q)
+ \mathbf{B}(\Q)\,\partial_x \Q = \mathbf{0} \,,
\end{equation}
where
\begin{equation}\label{eq:sve_QFBS}
\Q = \begin{bmatrix} h \\ q \\ z_b \end{bmatrix}, \quad
\mathbf{F}(\Q) =
\begin{bmatrix}
q \\
\dfrac{q^2}{h} + \dfrac{1}{2}gh^2 \\
q_b
\end{bmatrix}, \quad
\mathbf{B}(\Q) =
\begin{bmatrix}
0 & 0 & 0 \\
0 & 0 & gh \\
0 & 0 & 0
\end{bmatrix}.
\end{equation}

In quasi-linear form, the system reads
\begin{equation}\label{eq:sve_qlin}
\partial_t \Q + \A(\Q)\,\partial_x \Q = \mathbf{0} \,,
\qquad
\A(\Q) =
\frac{\partial \mathbf{F}}{\partial \Q}
+ \mathbf{B}(\Q) =
\begin{bmatrix}
0 & 1 & 0 \\
c^2-u^2 & 2u & c^2 \\
-u\psi & \psi & 0
\end{bmatrix},
\end{equation}
where $c=\sqrt{gh}$ and
\begin{equation}\label{eq:psi}
\psi = \frac{\partial q_b}{\partial q}.
\end{equation}
The third row of $\A$ assumes a closure that depends only on the velocity, for which
$\partial q_b/\partial h=-u\psi$; for the Grass closure \eqref{eq:grass},
$\psi=mq_b/q$. General closures, including \eqref{eq:mpm}, are treated in
\ref{app:cardano}.

\subsection{Eigenvalues}\label{sec:model_eig}

The characteristic polynomial of $\A$ is
\begin{equation}\label{eq:charpol}
\lambda^3 - 2u\,\lambda^2
+ \left[u^2-c^2(1+\psi)\right]\lambda
+ u\,c^2\psi = 0 \,.
\end{equation}
Normalised by $c$, the polynomial depends only on the
Froude number $Fr=u/c$ and the transport parameter $\psi$.
Its three roots, ordered as
$\lambda_1\leq\lambda_2\leq\lambda_3$, are obtained
by Cardano's method
\citep{ValianiCaleffi2008,carraro:2018DOT}
and are given in \ref{app:cardano}.
For the Grass closure~\eqref{eq:grass}, the three eigenvalues are real and distinct for $\psi>0$, and the system is strictly hyperbolic \citep{Carraro:2018}. For $u>0$, one eigenvalue is negative and two are positive, including under supercritical flow conditions.
For $u<0$, the signs are reversed.
In the absence of sediment transport, $\psi=0$,
one eigenvalue vanishes.

\subsection{Wave hierarchy and weak coupling}
\label{sec:model_hierarchy}

\begin{figure}[tbp]
\centering
\includegraphics[width=\columnwidth]{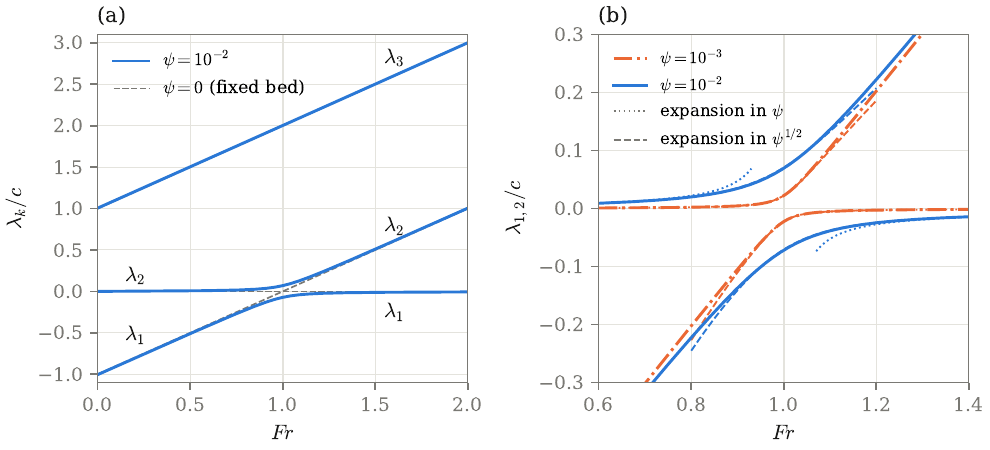}
\caption{Eigenvalues of the SWEX system
with the Grass closure \eqref{eq:grass} as a function of
the Froude number.
(a) The three eigenvalues for $\psi=10^{-2}$ (solid)
and the fixed-bed limit $\psi=0$ (dashed).
(b) Detail of the two slow eigenvalues around critical
conditions for $\psi=10^{-3}$ (dash-dotted) and
$\psi=10^{-2}$ (solid), with the expansions in powers
of $\psi$, \eqref{eq:lambdab} (dotted), and of
$\psi^{1/2}$, \eqref{eq:inner} (dashed).}
\label{fig:eigenvalues}
\end{figure}

In river flows, the transport parameter is typically small,
$\psi=O(10^{-5})$--$O(10^{-2})$
\citep{devries:1965,Lyn:2002,Carraro:2018}.
Expanding the roots of \eqref{eq:charpol} in powers of $\psi$
\citep{Carraro:2018} gives two hydrodynamic eigenvalues,
\begin{equation}\label{eq:lambdaH}
\lambda_{H1,H2} =
\left[Fr \mp 1 + O(\psi)\right]c \,,
\end{equation}
which approach the fixed-bed shallow-water eigenvalues,
and a morphodynamic eigenvalue,
\begin{equation}\label{eq:lambdab}
\lambda_b =
\left[\frac{Fr}{1-Fr^2}\,\psi + O(\psi^2)\right]c \,.
\end{equation}
The morphodynamic wave is slower by a factor $O(\psi)$; it lies between the two hydrodynamic waves in subcritical flow, but is the only upstream-propagating wave in supercritical flow (Fig.~\ref{fig:eigenvalues}a).
We refer to this separation of speeds as the wave hierarchy of the SWEX
system: for small $\psi$ and away from critical flow, the two fast waves
are, to leading order, those of the fixed-bed shallow-water equations,
which the bed modifies only at $O(\psi)$ (weak coupling), while the bed
evolves on a time scale longer by a factor $O(1/\psi)$.


The expansion \eqref{eq:lambdab} breaks down near
$Fr=1$, where it becomes singular
\citep{Lyn:1987,Colombini2022}.
In this region, $1-Fr^2=O(\psi^{1/2})$ and the
two slow characteristic speeds, normalised by $c$,
are of order $\psi^{1/2}$.
Their leading-order approximation is
\citep{Lyn:1987}
\begin{equation}\label{eq:inner}
\lambda_{1,2} \simeq
\frac{c}{4Fr}
\left[
-(1-Fr^2)
\mp \sqrt{(1-Fr^2)^2+8Fr^2\psi}
\right],
\qquad
1-Fr^2=O(\psi^{1/2}) \,.
\end{equation}
This approximation remains regular at critical flow
and matches the outer expansions when
$\psi\ll(1-Fr^2)^2$
(Fig.~\ref{fig:eigenvalues}b).
At $Fr=1$,
\begin{equation}\label{eq:critical}
\lambda_{1,2}\simeq
\mp c\sqrt{\psi/2} \,.
\end{equation}

Near critical flow, the hierarchy is lost: the two slow
eigenvalues remain distinct for $\psi>0$, but their eigenvectors become
nearly parallel as $\psi\to 0$, and the hydrodynamic and morphodynamic
waves interact strongly and cannot be treated separately. The solver
developed here therefore uses the hierarchy only to select the state at
which the coupled system is linearised: this state is obtained from the
fixed-bed Riemann problem, while the linearised problem retains the full
coupling, including near critical flow.

\section{A scalar model for the hierarchical solver}
\label{sec:burgers}

We illustrate the hierarchical construction using a scalar
conservation law whose flux is a small perturbation of the
Burgers flux. 

\subsection{A perturbed Burgers equation}
\label{sec:burgers_model}

Consider the scalar conservation law
\begin{equation}\label{eq:pburgers}
\partial_t u + \partial_x f(u) = 0 \,,
\qquad
f(u) =
\underbrace{\frac{1}{2}u^2}_{f_0(u)}
+ \varepsilon\,
\underbrace{\frac{1}{3}u^3}_{f_1(u)} \,,
\end{equation}
with characteristic speed
\begin{equation}\label{eq:pburgers_lambda}
\lambda(u) = f'(u) = u + \varepsilon u^2 \,.
\end{equation}
Here $f_0$ is the Burgers flux and $|\varepsilon|\ll 1$
measures the perturbation, playing a role analogous to
the transport parameter $\psi$ of the SWEX
system. We restrict attention to states for which the
flux is convex, $f''(u) = 1+2\varepsilon u>0$.
The Riemann problem with initial states $u_L$ and $u_R$
admits an exact solution. For $u_L>u_R$, the solution
is a shock propagating at the Rankine--Hugoniot speed
\begin{equation}\label{eq:pburgers_shock}
s = \frac{f(u_L)-f(u_R)}{u_L-u_R}
= \frac{u_L+u_R}{2}
+ \frac{\varepsilon}{3}
\left(u_L^2+u_Lu_R+u_R^2\right) \,.
\end{equation}
For $u_L<u_R$, the solution is a rarefaction satisfying
$\lambda(u)=x/t$, or
\begin{equation}\label{eq:pburgers_fan}
u(x/t) =
\frac{-1+\sqrt{1+4\varepsilon x/t}}{2\varepsilon} \,,
\qquad
\lambda(u_L)<\frac{x}{t}<\lambda(u_R) \,.
\end{equation}
The Godunov flux is $f(u(0))$, where $u(0)$ is the
solution sampled at $x/t=0$. In a transonic rarefaction,
$\lambda(u_L)<0<\lambda(u_R)$, the sampled state is
the sonic state $u(0)=0$.

\subsection{The hierarchical solver}
\label{sec:burgers_scheme}
We consider a grid of cells $[x_{i-1/2},x_{i+1/2}]$ of size $\Delta x$
and denote by $u_i^n$ the cell average at time $t^n$, with time step
$\Delta t$. The numerical flux at the interface $x_{i+1/2}$, with
$u_L=u_i^n$ and $u_R=u_{i+1}^n$, is constructed in three steps.

\begin{enumerate}

\item \emph{Base problem.}
Solve the Burgers Riemann problem with flux $f_0$ and sample its
solution at $x/t=0$. For a shock ($u_L>u_R$), let
$s_0=(u_L+u_R)/2$ denote the standard Burgers shock speed. If $s_0=0$,
the Burgers shock remains at the interface. In this case, the sign
of the perturbed shock speed $s$ in \eqref{eq:pburgers_shock}
determines whether we select the left state $u_L$ or the right state
$u_R$. The sampled state is
\begin{equation}\label{eq:burgers_uhat}
\hat u =
\begin{cases}
u_L, & s_0>0 \text{ or } (s_0=0 \text{ and } s>0),\\
u_R, & s_0<0 \text{ or } (s_0=0 \text{ and } s\le 0).
\end{cases}
\end{equation}
If both speeds vanish, $f(u_L)=f(u_R)$ and either state gives the
same numerical flux. For $u_L\le u_R$, sampling gives
\[
\hat u =
\begin{cases}
u_L, & 0<u_L,\\
0,   & u_L\le 0\le u_R,\\
u_R, & u_R<0.
\end{cases}
\]

\item \emph{Linearised problem.}
Freeze the characteristic speed of the full problem
at $\hat u$ and solve
\[
\partial_t u+\lambda(\hat u)\,\partial_x u=0
\]
with the original Riemann data $u_L$ and $u_R$.
The state sampled at $x/t=0$ is
\begin{equation}\label{eq:burgers_ustar}
u_* =
\begin{cases}
u_L & \text{if } \lambda(\hat u)>0 \,,\\
u_R & \text{if } \lambda(\hat u)<0 \,,\\
\hat u & \text{if } \lambda(\hat u)=0 \,.
\end{cases}
\end{equation}

\item \emph{Numerical flux.}
Evaluate the full flux at $u_*$,
\[
F_{i+1/2}=f(u_*) \,,
\]
and update the solution using
\begin{equation}\label{eq:burgers_update}
u_i^{n+1}
= u_i^n-\frac{\Delta t}{\Delta x}
\left(F_{i+1/2}-F_{i-1/2}\right) \,.
\end{equation}

\end{enumerate}

The scheme is conservative and consistent.
Under the convexity condition, the characteristic
speed $\lambda(u)=u(1+\varepsilon u)$ has the same
sign as $u$, and the sonic state coincides with
that of the Burgers equation. The hierarchical flux therefore agrees
with the exact Godunov flux for rarefactions,
including transonic ones.
For a shock with $s_0=0$, the state selected by
\eqref{eq:burgers_uhat} gives the exact Godunov flux.
For $s_0\ne0$, the hierarchical and Godunov fluxes can differ
only if $s_0$ and $s$ have opposite signs. By
\eqref{eq:pburgers_shock}, this requires
\[
0<|s_0|<
\frac{|\varepsilon|}{3}
\left(u_L^2+u_Lu_R+u_R^2\right).
\]
In that case their absolute difference is
\[
\left|f(u_L)-f(u_R)\right|=|s|\,(u_L-u_R).
\]
The selection of the linearisation state is
essential. For example, linearisation about the
arithmetic mean $\hat u=(u_L+u_R)/2$ may produce
a non-physical expansion shock in a transonic
rarefaction \citep{ToroBOOK2009}. Sampling the base
Riemann solution instead selects the sonic state
and preserves the rarefaction.

\subsection{Numerical results}
\label{sec:burgers_results}

\begin{figure}[tbp]
\centering
\includegraphics[width=\columnwidth]{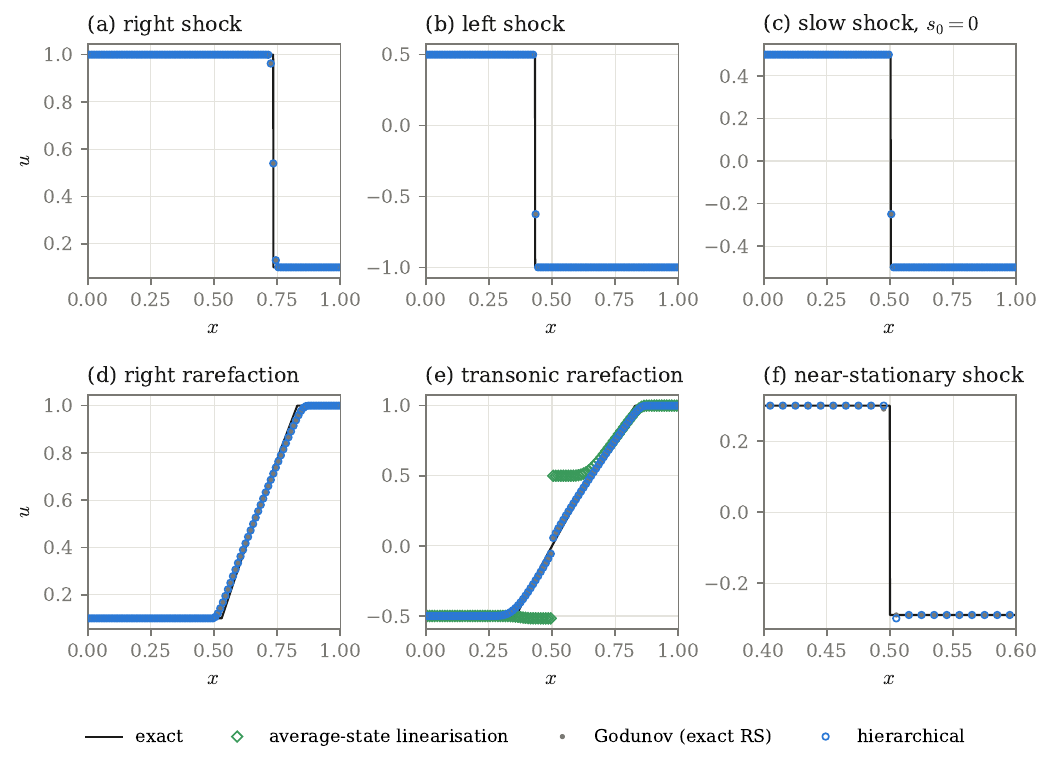}
\caption{Riemann problems for the perturbed Burgers
equation (\ref{app:tests}), computed with
100 cells. Exact solution (line), Godunov method
with the exact Riemann solver (dots), and hierarchical
solver (circles). In (c), $u_L=1/2$, $u_R=-1/2$ and
$\varepsilon=0.1$. The Burgers shock is stationary ($s_0=0$),
and the perturbed shock moves to the right ($s=1/120$), so the
solver selects the left state $u_L$. In (e), green diamonds show the solution
obtained by linearisation about the arithmetic mean.}
\label{fig:burgers_rp}
\end{figure}

We consider six Riemann problems on $[0,1]$, with the initial
discontinuity at $x=0.5$, covering the wave configurations of the convex
flux (\ref{app:tests}).
The computations use 100 cells and a CFL number
of 0.9 (Fig.~\ref{fig:burgers_rp}).
For the first five problems, the hierarchical
solver and the exact Godunov method agree to
machine precision, with differences below
$10^{-15}$. These include the slow shock with
$s_0=0$ and $s=1/120$ (Fig.~\ref{fig:burgers_rp}c),
and the transonic rarefaction
(Fig.~\ref{fig:burgers_rp}e).
In the latter case, linearisation about the
arithmetic mean produces an expansion shock.
For the nearly stationary shock in
Fig.~\ref{fig:burgers_rp}f, the Burgers and
full-system shock speeds have opposite signs.
The two methods differ only in the cells
adjacent to the shock, by equal and opposite
amounts, consistently with conservation.

\subsection{Extension to the SWEX system}
\label{sec:burgers_to_sve}

The construction extends to the SWEX
system as follows.

\begin{itemize}

\item The base problem is the fixed-bed shallow-water
system, with the bed step treated by hydrostatic
reconstruction.

\item The linearisation state is the hydrodynamic
state $\hat{\mathbf{U}}=(\hat h,\hat q)$ sampled
at $x/t=0$ from the base Riemann solution.

\item The scalar characteristic speed
$\lambda(\hat u)$ is replaced by the matrix
$\hat\A=\A(\hat{\mathbf{U}})$, retaining the
coupling between hydrodynamic and morphodynamic waves.

\item The numerical flux is replaced by
path-conservative fluctuations evaluated in flux form.

\end{itemize}

Two cases require special treatment. At vanishing sediment transport,
$\psi=0$, the system becomes degenerate; a no-transport branch then
recovers the fixed-bed solver (Section~\ref{sec:method_fluct}). Near
critical flow, $Fr\simeq 1$, two eigenvalues approach each other and
their eigenvectors become nearly parallel; transonic rarefactions are
treated by the sampled sonic state and a sonic-point correction
(Section~\ref{sec:method_properties}), but the linearised problem
remains reliable only for jumps that are small compared with the
separation of the two slow eigenvalues (\ref{app:critical}).

\section{The hierarchical linearised Riemann solver}
\label{sec:method}

We construct a first-order path-conservative solver for the
SWEX system. At each interface, the numerical
fluctuations are evaluated from an intermediate state obtained
by a four-step hierarchical procedure.  The extension to second order is given in
Section~\ref{sec:second_order}.

\subsection{Path-conservative framework}
\label{sec:method_pc}
On the grid of Section~\ref{sec:burgers}, with cells
$I_i=[x_{\im},x_{\ip}]$, we denote by $\Q_i^n$ the cell average of the
state vector at time $t^n$.
A first-order path-conservative scheme
\citep{Pares:2006,Castro:2008} reads
\begin{equation}\label{eq:update}
\Q_i^{n+1} =
\Q_i^n -
\frac{\Delta t}{\Delta x}
\left(
\mathbf{D}^+_{\im}+\mathbf{D}^-_{\ip}
\right) \,,
\end{equation}
where $\mathbf{D}^{\mp}_{\ip}=
\mathbf{D}^{\mp}(\Q_L,\Q_R)$ are the fluctuations
at the interface $x_{\ip}$, with
$\Q_L=\Q_i^n$ and $\Q_R=\Q_{i+1}^n$.
We compute the time step using the maximum characteristic speed of the fixed-bed shallow-water equations,
\begin{equation}\label{eq:timestep_1d}
\Delta t = \mathrm{CFL}\,
\frac{\Delta x}{\max_i \bigl(|u_i^n| + c_i^n\bigr)},
\end{equation}
where $\mathrm{CFL}$ is the Courant number.

The fluctuations satisfy
\begin{equation}\label{eq:pathcons}
\begin{gathered}
\mathbf{D}^-(\Q_L,\Q_R)+
\mathbf{D}^+(\Q_L,\Q_R)
=
\int_0^1
\A\big(\boldsymbol{\Phi}(s)\big)
\frac{\partial\boldsymbol{\Phi}}{\partial s}\,ds \,,
\\
\mathbf{D}^{\pm}(\Q,\Q)=\mathbf{0} \,,
\end{gathered}
\end{equation}
where $\boldsymbol{\Phi}(s)$ is a path connecting
$\Q_L$ and $\Q_R$. The family of paths defines
the non-conservative product across discontinuities
\citep{Dal_Maso:1995}.

In a Godunov-type scheme, the fluctuations are
constructed from the intermediate state
$\Q^*_{\ip}$ sampled at $x/t=0$ from an
approximate Riemann solution \citep{Munoz:2007}:
\begin{equation}\label{eq:fluct_def}
\begin{gathered}
\mathbf{D}^-_{\ip}
=
\mathbf{D}(\Q_L\to\Q^*_{\ip}) \,,
\qquad
\mathbf{D}^+_{\ip}
=
\mathbf{D}(\Q^*_{\ip}\to\Q_R) \,,
\\
\mathbf{D}(\Q_A\to\Q_B)
=
\int_0^1
\A\big(\boldsymbol{\Psi}(s)\big)
(\Q_B-\Q_A)\,ds \,,
\end{gathered}
\end{equation}
where $\boldsymbol{\Psi}(s)=\Q_A+s(\Q_B-\Q_A)$.
The arrow in $\mathbf{D}(\Q_A\to\Q_B)$ indicates
integration along this segment from $\Q_A$ to $\Q_B$.
The complete path is
$\Q_L\to\Q^*_{\ip}\to\Q_R$.

\subsection{Fluctuations in flux form}
\label{sec:method_fluxform}

Using
$\A=\partial\mathbf{F}/\partial\Q+\mathbf{B}$,
the segment integral \eqref{eq:fluct_def}
can be evaluated exactly:
\begin{equation}\label{eq:fluxform}
\mathbf{D}(\Q_A\to\Q_B)
=
\mathbf{F}(\Q_B)-\mathbf{F}(\Q_A)
+
\begin{bmatrix}
0\\[2pt]
g\,\dfrac{h_A+h_B}{2}(z_{b,B}-z_{b,A})\\[2pt]
0
\end{bmatrix}.
\end{equation}
The conservative contribution is the difference of the physical fluxes,
while the non-conservative bed-slope term is integrated analytically.
Since the bed-slope term acts only on the momentum equation, the mass
and sediment components of $\mathbf{D}^-_{\ip}+\mathbf{D}^+_{\ip}$ are
differences of physical fluxes for any intermediate state; summed over
the cells they telescope, and the scheme conserves water and sediment to
machine precision. Momentum is not a conserved quantity, because of the
bed-slope term. In conventional path-conservative implementations, the
integral of $\A(\boldsymbol{\Psi}(s))$ is approximated by Gauss
quadrature \citep{DumbserToro:2011JSC,carraro:2018DOT,DazziFerrari:2026}.
The mass component remains exact, because the first row of $\A$ is
constant, but the sediment component does not, because the bedload flux
is not a polynomial along the path. For comparison, we implement the
Dumbser--Osher--Toro (DOT) solver both with its original quadrature and
with the exact flux-form evaluation of the conservative part.

\subsection{Steps 1 and 2: the hydrodynamic base problem}
\label{sec:method_base}

\begin{figure}[tbp]
\centering
\includegraphics[width=\columnwidth]{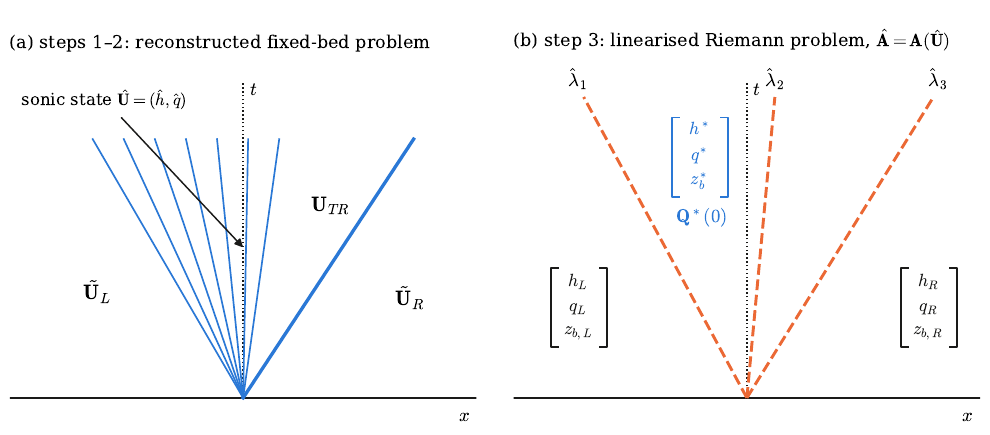}
\caption{Hierarchical construction of the
intermediate state in the $x$--$t$ plane.
(a) Steps 1--2: fixed-bed shallow-water
Riemann problem for the reconstructed states,
with a transonic left rarefaction and a right
shock. Sampling along $x/t=0$ (dotted line)
gives the sonic state $\hat{\mathbf{U}}$.
(b) Step 3: Riemann problem of the
shallow-water--Exner system linearised about
$\hat{\mathbf{U}}$, using the original data.
The intermediate state $\Q^*(0)$ lies between
waves of negative and positive speeds.}
\label{fig:hierarchical_sve}
\end{figure}

The first two steps determine the hydrodynamic
state used to linearise the coupled system
(Fig.~\ref{fig:hierarchical_sve}a).
We denote by $\mathbf{U}=(h,q)$ the
hydrodynamic variables.

\emph{Step 1: hydrostatic reconstruction.}
Following \citet{Audusse:2004}, we reconstruct
the depths with respect to the interface bed
elevation:
\begin{equation}\label{eq:hr}
\begin{gathered}
z_{int}=\max(z_{b,L},z_{b,R}) \,,
\\
\tilde h_K=
\max(0,h_K+z_{b,K}-z_{int}) \,,
\qquad K=L,R \,.
\end{gathered}
\end{equation}
The reconstructed velocity is
$\tilde u_K=u_K$ for $\tilde h_K>0$
and zero otherwise.
The states
$\tilde{\mathbf{U}}_K=
(\tilde h_K,\tilde h_K\tilde u_K)$
define a fixed-bed shallow-water Riemann problem.
The reconstructed states are used only to
determine the linearisation state;
the subsequent coupled problem retains the
original data, including the bed step.

\emph{Step 2: frozen state.}
We solve the fixed-bed shallow-water Riemann
problem with data
$\tilde{\mathbf{U}}_L$ and
$\tilde{\mathbf{U}}_R$ and sample its solution
at $x/t=0$, obtaining
$\hat{\mathbf{U}}=(\hat h,\hat q)$,
with $\hat q=\hat h\hat u$.

We use the two-rarefaction approximate Riemann
solver (TRRS)
\citep{ToroBOOK2009,Toro:2024}.
The solver is explicit, preserves positive
depths, and gives the exact interface state
within rarefaction fans, including the sonic
state in transonic rarefactions.
The sampling procedure is given in
\ref{app:trrs}.

The frozen state defines the matrix
\begin{equation}\label{eq:frozen_matrix}
\hat\A=\A(\hat h,\hat q)=
\begin{bmatrix}
0 & 1 & 0\\
\hat c^2-\hat u^2 & 2\hat u & \hat c^2\\
-\hat u\hat\psi & \hat\psi & 0
\end{bmatrix},
\qquad
\hat c=\sqrt{g\hat h},
\quad
\hat\psi=\psi(\hat h,\hat q).
\end{equation}
Its eigenvalues
$\hat\lambda_1<\hat\lambda_2<\hat\lambda_3$
are computed in closed form, by an expansion of
the fast root and deflation (\ref{app:cardano}),
at about one fifth of the cost of Cardano's
formulas.
The derivatives of the bedload closure are
evaluated at the frozen state;
the bed elevation does not enter $\hat\A$.

\subsection{Step 3: the linearised Riemann problem}
\label{sec:method_lrp}

We introduce the coupling between flow and bed
by solving the linear Riemann problem
\begin{equation}\label{eq:lrp_system}
\partial_t\Q+\hat\A\,\partial_x\Q=\mathbf{0},
\qquad
\Q(x,0)=
\begin{cases}
\Q_L & x<0\,,\\
\Q_R & x>0\,.
\end{cases}
\end{equation}
The original states include the bed elevation
jump. The solution consists of three waves
propagating with speeds $\hat\lambda_k$
(Fig.~\ref{fig:hierarchical_sve}b).
The intermediate state at $x/t=0$ follows from the solution of the
linear Riemann problem \citep[Chapter~2]{ToroBOOK2009},
\begin{equation}\label{eq:lrp}
\begin{aligned}
\Q^*(0)
&=
\Q_L+
\sum_{\hat\lambda_k<0}
\alpha_k\hat{\mathbf r}_k
\\
&=
\Q_L+\hat{\mathbf P}^-\,\Delta\Q,
\qquad
\Delta\Q=\Q_R-\Q_L
=\sum_{k=1}^3\alpha_k\hat{\mathbf r}_k\,,
\end{aligned}
\end{equation}
where $\hat{\mathbf r}_k$ are the right
eigenvectors of $\hat\A$ and
$\hat{\mathbf P}^-$ is the spectral projector
onto the negative-speed eigenspace.

The projector can be evaluated without
computing eigenvectors.
Let $H(\lambda)=1$ for $\lambda<0$
and $H(\lambda)=0$ otherwise.
For distinct eigenvalues,
$\hat{\mathbf P}^-=H(\hat\A)$ is the
quadratic polynomial in $\hat\A$ interpolating
$H$ at the three eigenvalues
\citep[Sylvester's formula, see][]{Higham:2008}.

In Newton form,
\begin{equation}\label{eq:newton}
\begin{gathered}
\Q^*(0) = \Q_L + H[\hat\lambda_1]\,\Delta\Q
+ H[\hat\lambda_1,\hat\lambda_2]\,\mathbf v_1
+ H[\hat\lambda_1,\hat\lambda_2,\hat\lambda_3]\,\mathbf v_2 \,,
\\
\mathbf v_1 = (\hat\A-\hat\lambda_1\mathbf I)\,\Delta\Q \,,
\qquad
\mathbf v_2 = (\hat\A-\hat\lambda_2\mathbf I)\,\mathbf v_1 \,.
\end{gathered}
\end{equation}
Here
\[
H[a,b]=\frac{H(b)-H(a)}{b-a},
\qquad
H[a,b,c]=\frac{H[b,c]-H[a,b]}{c-a}
\]
are the divided differences of $H$.

For $\hat u>0$, only $\hat\lambda_1$ is
negative, whereas for $\hat u<0$ only
$\hat\lambda_3$ is positive
(Section~\ref{sec:model_eig}).
Equation~\eqref{eq:newton} therefore reduces to
\begin{equation}\label{eq:newton_explicit}
\Q^*(0)=
\begin{cases}
\displaystyle
\Q_L+
\frac{
(\hat\A-\hat\lambda_2\mathbf I)
(\hat\A-\hat\lambda_3\mathbf I)
}{
(\hat\lambda_1-\hat\lambda_2)
(\hat\lambda_1-\hat\lambda_3)
}\Delta\Q,
& \hat u>0\,,
\\[16pt]
\displaystyle
\Q_R-
\frac{
(\hat\A-\hat\lambda_1\mathbf I)
(\hat\A-\hat\lambda_2\mathbf I)
}{
(\hat\lambda_3-\hat\lambda_1)
(\hat\lambda_3-\hat\lambda_2)
}\Delta\Q,
& \hat u<0\,.
\end{cases}
\end{equation}

The intermediate state requires only the
eigenvalues, two sparse matrix--vector
products, and scalar operations.
No eigenvectors or linear system solutions
are required.
The behaviour near critical conditions is
examined in \ref{app:critical}.

\subsection{Step 4: fluctuations}
\label{sec:method_fluct}

The fluctuations follow from
\eqref{eq:fluct_def} and \eqref{eq:fluxform}:
\begin{equation}\label{eq:fluct_final}
\begin{aligned}
\mathbf{D}^-_{\ip}
={}&
\mathbf{F}(\Q^*)-\mathbf{F}(\Q_L)
+
\begin{bmatrix}
0\\[2pt]
g\,\dfrac{h_L+h^*}{2}(z_b^*-z_{b,L})\\[2pt]
0
\end{bmatrix},
\\[5pt]
\mathbf{D}^+_{\ip}
={}&
\mathbf{F}(\Q_R)-\mathbf{F}(\Q^*)
+
\begin{bmatrix}
0\\[2pt]
g\,\dfrac{h^*+h_R}{2}(z_{b,R}-z_b^*)\\[2pt]
0
\end{bmatrix}.
\end{aligned}
\end{equation}
Here $\Q^*=(h^*,q^*,z_b^*)$ and the
sediment flux in $\mathbf{F}(\Q^*)$
is evaluated from the bedload closure
at the intermediate state.
The solution is updated with \eqref{eq:update}.


\emph{Absence of sediment transport.}
When $\hat\psi=0$, the bed wave is stationary.
At $\hat u=\hat c$, two eigenvalues vanish
and the matrix $\hat\A$ is not diagonalisable.
We therefore use the frozen hydrodynamic
state directly:
\begin{equation}\label{eq:notransport}
\Q^*(0)=
(\hat h,\hat q,z_{int}),
\qquad
\hat\psi<10^{-8}.
\end{equation}
This branch recovers the Godunov-type
fixed-bed solver; it is a deliberate choice
rather than the limit of the coupled
linearised problem (\ref{app:critical}).
If the reconstructed interface depth vanishes,
$\hat h=0$, the interface is treated as
impermeable, with each side acting as a wall.
The corresponding states are
\[
\Q^*_K=
\left(
0,0,
\min(z_{int},h_K+z_{b,K})
\right),
\qquad K=L,R.
\]
The present treatment provides a simplified handling of wet--dry interfaces. A more complete treatment, following the approach of \citet{DazziFerrari:2026}, could be incorporated in future developments.

\subsection{Properties}
\label{sec:method_properties}

The solver is consistent, since $\Q^*=\Q$ for $\Q_L=\Q_R=\Q$, and it
preserves the lake at rest over arbitrary bed steps: hydrostatic
reconstruction gives a state at rest, \eqref{eq:notransport} applies,
and both fluctuations vanish (\ref{app:wb}).


In transonic rarefactions, the base Riemann
problem selects the sonic state for
linearisation. This prevents the expansion
shocks associated with Roe-type linearisation
(Section~\ref{sec:results_transcritical}).
However, bed coupling splits the transonic
wave into two slow waves with speeds
$\simeq\mp\hat c\sqrt{\hat\psi/2}$.
When their separation is small relative
to the interface jump, the linearised
problem may not resolve the expansion
correctly (\ref{app:critical}).

\emph{Sonic-point correction.}
We use a correction of the type proposed by
\citet{HartenHyman:1983}:
\begin{equation}\label{eq:sonicfix}
\begin{gathered}
\mathbf{D}^{\mp}_{\ip}
\leftarrow
\mathbf{D}^{\mp}_{\ip}
\mp\frac12\mathbf{G}(\hat\A)\Delta\Q\,,
\\[3pt]
G(\lambda)=
\begin{cases}
\dfrac{(|\lambda|-\delta)^2}{2\delta},
& |\lambda|<\delta\,,
\\[5pt]
0, & |\lambda|\ge\delta\,.
\end{cases}
\end{gathered}
\end{equation}
The function $G$ acts on the eigenvalues
of the coupled matrix $\hat\A$; only the
threshold $\delta$ is taken from the
hydrodynamic base problem. It is the spread
$\delta=\sigma_R-\sigma_L$ of the transonic
characteristic speed $\sigma=u-c$ or $u+c$
across the expansion.
The speeds $\sigma_L$ and $\sigma_R$
are evaluated at the reconstructed states
and the middle state $\mathbf{U}_{TR}$ of the
base Riemann problem
when the corresponding wave is a
transonic rarefaction, and at the two
reconstructed states otherwise
(\ref{app:trrs}). The correction is applied only at
transonic expansions.
The vector $\mathbf{G}(\hat\A)\Delta\Q$
is evaluated with \eqref{eq:newton},
replacing $H$ by $G$.
No eigenvectors are required.
The sum of the fluctuations is unchanged,
preserving conservation and consistency.


The complete interface algorithm is summarised below.

\begin{tcolorbox}[
  colback=white,
  colframe=black!60,
  boxrule=0.5pt,
  arc=2pt,
  left=4pt,
  right=4pt,
  title={Hierarchical linearised Riemann solver
         at the interface $x_{\ip}$},
  fonttitle=\small\bfseries,
  colbacktitle=black!8,
  coltitle=black,
  fontupper=\small
]

Data:
$\Q_L=(h_L,q_L,z_{b,L})$,
$\Q_R=(h_R,q_R,z_{b,R})$.

\begin{enumerate}

\item \emph{Hydrostatic reconstruction.}
Compute $z_{int}$,
$\tilde{\mathbf U}_L$ and
$\tilde{\mathbf U}_R$ from \eqref{eq:hr}.

\item \emph{Frozen state.}
Solve the fixed-bed Riemann problem using
TRRS and sample at $x/t=0$
(\ref{app:trrs}).
Obtain $\hat{\mathbf U}=(\hat h,\hat q)$
and evaluate $\hat\psi$.

\item \emph{Intermediate state.}
If $\hat h=0$, use the dry-interface
wall treatment.
For $\hat\psi<10^{-8}$, use
\eqref{eq:notransport}.
Otherwise, compute the eigenvalues from
\eqref{eq:series}--\eqref{eq:deflation}
and $\Q^*$ from \eqref{eq:newton_explicit}.

\item \emph{Fluctuations.}
Use \eqref{eq:fluct_final}.
Apply the sonic-point correction
\eqref{eq:sonicfix} at transonic expansions.

\end{enumerate}

Update:
\[
\Q_i^{n+1}
=
\Q_i^n-
\frac{\Delta t}{\Delta x}
\left(
\mathbf{D}^+_{\im}
+
\mathbf{D}^-_{\ip}
\right).
\]

\end{tcolorbox}
\section{Second-order extension}\label{sec:second_order}

We extend the first-order scheme to second order in space and time using the ADER approach \citep{Toro:2001}.
Following \citet{Siviglia:2022}, the method combines a non-linear
reconstruction with the solution of a generalised Riemann problem,
approximated by a conventional Riemann problem with evolved data
\citep{harten:1987,castro_crist:2008}.
The hierarchical solver of Section~\ref{sec:method} is applied
unchanged to these data.

\subsection{Non-linear reconstruction}
\label{sec:second_order_rec}

In each cell $I_i$, the solution at time $t^n$ is represented by
the linear polynomial
\begin{equation}\label{eq:polyn}
\mathbf{p}_i(x) =
\Q_i^n + (x-x_i)\,\boldsymbol{\Delta}_i \,,
\qquad
x_i = \frac{x_{\im}+x_{\ip}}{2} \,,
\end{equation}
where the slope $\boldsymbol{\Delta}_i$ is computed componentwise
using the AENO-C reconstruction  \citep{Yajaman:2025,Toro:2020}:
\begin{equation}\label{eq:aeno}
\begin{aligned}
\boldsymbol{\Delta}_i
&= \frac{1}{2}\left(1+\omega(s)\right)
   \boldsymbol{\Delta}_{\im}
 + \frac{1}{2}\left(1-\omega(s)\right)
   \boldsymbol{\Delta}_{\ip} \,,
\\
s &= \frac{|\boldsymbol{\Delta}_{\im}|}
         {|\boldsymbol{\Delta}_{\ip}|} \,,
\qquad
\omega(s) = e^{-s^2}-e^{-1/s^2} \,.
\end{aligned}
\end{equation}
Here
$\boldsymbol{\Delta}_{\im}=(\Q_i^n-\Q_{i-1}^n)/\Delta x$
and
$\boldsymbol{\Delta}_{\ip}=(\Q_{i+1}^n-\Q_i^n)/\Delta x$
are the one-sided differences. The ratio $s$ and the
weighting function are evaluated componentwise, and the
reconstructed slope is set to zero if either one-sided
difference vanishes.
Unlike the original AENO weighting function \citep{Toro:2020},
the AENO-C weighting function \citep{Yajaman:2025} satisfies
$\omega(1/s)=-\omega(s)$. Interchanging the left and right
one-sided differences therefore interchanges their weights,
so the reconstruction introduces no preference for either direction.
The boundary extrapolated values are
\begin{equation}\label{eq:bev}
\begin{aligned}
\Q_i^L &= \mathbf{p}_i(x_{\im})
       = \Q_i^n-\frac{\Delta x}{2}\boldsymbol{\Delta}_i \,,
\\
\Q_i^R &= \mathbf{p}_i(x_{\ip})
       = \Q_i^n+\frac{\Delta x}{2}\boldsymbol{\Delta}_i \,.
\end{aligned}
\end{equation}

\subsection{Evolution of the boundary extrapolated values}
\label{sec:second_order_evol}

The boundary extrapolated values are evolved by half a time step
using a Taylor expansion in time. The time derivative follows
from the governing equations through the Cauchy--Kovalevskaya
procedure,
$\partial_t\Q=-\A(\Q)\,\partial_x\Q$.
We approximate this derivative by its cell average evaluated
on the reconstruction \eqref{eq:polyn}:
\begin{equation}\label{eq:ck_average}
\frac{1}{\Delta x}
\int_{x_{\im}}^{x_{\ip}}
\A\big(\mathbf{p}_i(x)\big)
\,\partial_x\mathbf{p}_i\,dx
=
\frac{1}{\Delta x}
\mathbf{D}\left(\Q_i^L\to\Q_i^R\right) \,.
\end{equation}
Since the reconstruction is linear, the integral follows
the segment joining $\Q_i^L$ and $\Q_i^R$ and is evaluated
exactly using \eqref{eq:fluxform}.
The evolved values are therefore
\begin{equation}\label{eq:evolved}
\begin{aligned}
\overline{\Q}_i^L
&= \Q_i^L
-\frac{\Delta t}{2\Delta x}
\mathbf{D}\left(\Q_i^L\to\Q_i^R\right) \,,
\\
\overline{\Q}_i^R
&= \Q_i^R
-\frac{\Delta t}{2\Delta x}
\mathbf{D}\left(\Q_i^L\to\Q_i^R\right) \,.
\end{aligned}
\end{equation}


\subsection{Fully discrete scheme}
\label{sec:second_order_scheme}
Integration of \eqref{eq:sve_cons_noncons} over the space--time
control volume $[x_{\im},x_{\ip}]\times[t^n,t^{n+1}]$ gives the
update of second-order path-conservative schemes
\citep{Castro2006,Pares:2006,Toro:2024}:
\begin{equation}\label{eq:update2}
\Q_i^{n+1}
=
\Q_i^n
-\frac{\Delta t}{\Delta x}
\left(
\mathbf{D}^+_{\im}
+\mathbf{D}^-_{\ip}
+\mathbf{D}^{int}_i
\right) \,.
\end{equation}
The interface fluctuations account for the jumps at the cell
boundaries, while the internal term
\begin{equation}\label{eq:internal_def}
\mathbf{D}^{int}_i
=
\frac{1}{\Delta t}
\int_{t^n}^{t^{n+1}}\!\!\int_{x_{\im}}^{x_{\ip}}
\A\big(\mathbf{p}_i(x,t)\big)\,
\partial_x\mathbf{p}_i(x,t)\,dx\,dt
\end{equation}
accounts for the variation of the reconstructed solution
$\mathbf{p}_i(x,t)$ within the cell
\citep{Toro:2024}.
It is present only in schemes of order higher than one: at first
order the reconstruction is constant in each cell, and
$\mathbf{D}^{int}_i=\mathbf{0}$.
The internal term is approximated in time by the midpoint
rule. Since both boundary extrapolated values receive
the same correction in \eqref{eq:evolved}, their difference
is unchanged. Hence,
\begin{equation}\label{eq:internal}
\mathbf{D}^{int}_i
=
\mathbf{D}\left(
\overline{\Q}_i^L\to\overline{\Q}_i^R
\right) \,,
\end{equation}
which is evaluated exactly in flux form using
\eqref{eq:fluxform}.
Since the fluctuations and the internal term are all evaluated in flux form, their mass and sediment components telescope to
$\mathbf{F}(\Q^*_{\ip})-\mathbf{F}(\Q^*_{\im})$, and water and
sediment are conserved to machine precision. 

The second-order scheme also preserves the lake at rest: AENO-C
reconstruction and the predictor leave a flat free surface at rest
unchanged, and all fluctuations vanish (\ref{app:wb}).

The complete second-order procedure is:

\begin{enumerate}

\item Compute the AENO-C slopes and boundary
      extrapolated values \eqref{eq:bev}.

\item Evolve the boundary values by half a time step
      using \eqref{eq:evolved}.

\item Compute the interface fluctuations with the
      hierarchical solver of Section~\ref{sec:method},
      using the evolved states.

\item Evaluate the internal term \eqref{eq:internal}
      and update the solution with \eqref{eq:update2}.

\end{enumerate}

The second-order computations use the same time-step estimate as the first-order scheme, \eqref{eq:timestep_1d}.
\section{Extension to two space dimensions}\label{sec:2d}

The hierarchical solver extends to two space dimensions
through the rotational invariance of the shallow-water--Exner
equations \citep{Toro:2024,ToroCastroVanzoSiviglia:2022}.
At each cell interface, a one-dimensional Riemann problem
is solved in the normal direction. We first examine its
eigenstructure and then describe the resulting scheme
on Cartesian grids.

\subsection{Governing equations}\label{sec:2d_eqs}

In two space dimensions, the shallow-water--Exner
system reads
\begin{equation}\label{eq:sve2d}
\partial_t \Q
+\partial_x\mathbf{F}(\Q)
+\partial_y\mathbf{G}(\Q)
+\mathbf{B}_x(\Q)\,\partial_x\Q
+\mathbf{B}_y(\Q)\,\partial_y\Q
=\mathbf{0} \,,
\end{equation}
where
\begin{equation}\label{eq:sve2d_FG}
\Q=
\begin{bmatrix}
h\\q_x\\q_y\\z_b
\end{bmatrix},
\qquad
\mathbf{F}(\Q)=
\begin{bmatrix}
q_x\\[2pt]
\dfrac{q_x^2}{h}+\dfrac{1}{2}gh^2\\[4pt]
\dfrac{q_xq_y}{h}\\[4pt]
q_{bx}
\end{bmatrix},
\qquad
\mathbf{G}(\Q)=
\begin{bmatrix}
q_y\\[2pt]
\dfrac{q_xq_y}{h}\\[4pt]
\dfrac{q_y^2}{h}+\dfrac{1}{2}gh^2\\[4pt]
q_{by}
\end{bmatrix}.
\end{equation}
Here $\mathbf{q}=(q_x,q_y)=h\mathbf{u}$ is the
discharge per unit width and $\mathbf{u}=(u,v)$
the depth-averaged velocity.
The only non-zero entries of the non-conservative
matrices are
$(\mathbf{B}_x)_{24}=(\mathbf{B}_y)_{34}=gh$.

The two-dimensional Grass closure is
\begin{equation}\label{eq:grass2d}
\mathbf{q}_b
=A_g|\mathbf{u}|^{m-1}\mathbf{u} \,,
\end{equation}
where $\mathbf{q}_b=(q_{bx},q_{by})$.
The bedload flux is parallel to the velocity
and depends on the flow through $\mathbf{u}$.

\subsection{The normal Riemann problem and its eigenstructure}
\label{sec:2d_eig}

At an interface with unit normal $\mathbf{n}=(n_x,n_y)$ and tangent
$\mathbf{t}=(-n_y,n_x)$, the state is rotated into the normal frame,
\begin{equation}\label{eq:rotation}
\Q_n=\mathbf{T}\Q
=
\begin{bmatrix}
h\\q_n\\q_t\\z_b
\end{bmatrix},
\qquad
\mathbf{T}=
\begin{bmatrix}
1&0&0&0\\
0&n_x&n_y&0\\
0&-n_y&n_x&0\\
0&0&0&1
\end{bmatrix},
\end{equation}
where $q_n=\mathbf{q}\cdot\mathbf{n}$ and $q_t=\mathbf{q}\cdot\mathbf{t}$
are the normal and tangential discharges. Since $\mathbf{T}$ is
orthogonal, $\mathbf{T}^{-1}=\mathbf{T}^{\mathsf T}$, and the normal
flux satisfies
\[
n_x\mathbf{F}(\Q)+n_y\mathbf{G}(\Q)
=
\mathbf{T}^{-1}\mathbf{F}(\Q_n),
\]
with the corresponding transformation for the non-conservative terms
\citep{Toro:2024}.

The normal Riemann problem therefore takes the form
$\partial_t\Q_n+\A_n(\Q_n)\partial_\xi\Q_n=\mathbf{0}$,
where $\xi$ is the normal coordinate and
\begin{equation}\label{eq:An}
\A_n=
\begin{bmatrix}
0 & 1 & 0 & 0\\
c^2-u_n^2 & 2u_n & 0 & c^2\\
-u_nu_t & u_t & u_n & 0\\
\psi_h & \psi_n & \psi_t & 0
\end{bmatrix},
\qquad
\begin{aligned}
\psi_h&=\frac{\partial q_{bn}}{\partial h},\\
\psi_n&=\frac{\partial q_{bn}}{\partial q_n},\\
\psi_t&=\frac{\partial q_{bn}}{\partial q_t},
\end{aligned}
\end{equation}
with $u_n=q_n/h$, $u_t=q_t/h$ and
$q_{bn}=\mathbf{q}_b\cdot\mathbf{n}$.
One eigenvalue of $\A_n$ is $u_n$, associated
with the shear wave. The remaining three are
the roots of a cubic polynomial
\citep{DazziFerrari:2026}.

For any closure $q_{bn}(h,q_n,q_t)$, expanding the determinant along the
third column gives
\[
\det(\lambda\mathbf{I}-\A_n)
=
(\lambda-u_n)
\left[
\lambda^3-2u_n\lambda^2
+\bigl(u_n^2-c^2(1+\psi_n)\bigr)\lambda
-c^2(\psi_h+u_t\psi_t)
\right],
\]
that is, the shear eigenvalue $u_n$ and the one-dimensional polynomial
\eqref{eq:charpol_general} with $u=u_n$, $\psi_q=\psi_n$ and $\psi_h$
replaced by $\psi_h+u_t\psi_t$. If $q_{bn}$ depends on the flow only
through the velocity $(u_n,u_t)$, the chain rule gives
$\psi_h=-u_n\psi_n-u_t\psi_t$, and the cubic reduces to the
one-dimensional characteristic polynomial \eqref{eq:charpol} with
$u=u_n$ and $\psi=\psi_n$. The eigenvalue properties of the
one-dimensional system then carry over to the normal problem: for
$\psi_n>0$ and $u_n>0$, exactly one of the three coupled eigenvalues is
negative, and the two slow waves interact near $|u_n|=c$. For the Grass
closure \eqref{eq:grass2d},
\begin{equation}\label{eq:psin}
\psi_n=
\frac{A_g}{h}|\mathbf{u}|^{m-1}
\left[
1+(m-1)\frac{u_n^2}{|\mathbf{u}|^2}
\right],
\end{equation}
which reduces to $\psi=mq_b/q$ when $u_t=0$. In the computations, the
eigenvalues are obtained with the fast-root expansion and quadratic
deflation of \ref{app:cardano}, with the same substitutions.

\subsection{The hierarchical solver at a cell interface}
\label{sec:2d_solver}

The four steps of Section~\ref{sec:method}
are applied to the rotated states \eqref{eq:rotation}.

\begin{enumerate}

\item \emph{Hydrostatic reconstruction.}
The depths are reconstructed according to
\eqref{eq:hr}. Both velocity components are
set to zero where the reconstructed depth
vanishes.

\item \emph{Frozen state.}
The normal components $(\hat h,\hat u_n)$
are obtained from the TRRS
(\ref{app:trrs}) applied to
$(\tilde h_K,\tilde u_{n,K})$.
The tangential velocity is selected by
upwinding across the shear wave:
\[
\hat u_t=
\begin{cases}
\tilde u_{t,L}, & \hat u_n\geq 0,\\
\tilde u_{t,R}, & \hat u_n<0.
\end{cases}
\]
This follows the exact shallow-water Riemann
solution, in which the tangential velocity
is transported by the shear wave
\citep{Toro:2024}.

\item \emph{Linearised Riemann problem.}
The frozen state defines
$\hat\A_n=\A_n(\hat h,\hat q_n,\hat q_t)$.
The intermediate state is
\[
\Q_n^*
=
\Q_L+H(\hat\A_n)\Delta\Q,
\]
where $\Q_L$ and $\Delta\Q$ now denote rotated states and $H$ is
the step function defined in Section~\ref{sec:method_lrp}.

For the four eigenvalues
$\hat\lambda_1\leq\cdots\leq\hat\lambda_4$,
the Newton interpolation becomes
\begin{equation}\label{eq:newton4}
\begin{aligned}
\Q_n^*
&=
\Q_L+
\sum_{k=0}^{3}
H[\hat\lambda_1,\ldots,\hat\lambda_{k+1}]
\,\mathbf{v}_k \,,
\\
\mathbf{v}_0&=\Delta\Q,
\qquad
\mathbf{v}_k=
(\hat\A_n-\hat\lambda_k\mathbf{I})
\mathbf{v}_{k-1},
\quad k=1,2,3.
\end{aligned}
\end{equation}
Compared with the one-dimensional case,
one additional matrix--vector product is required.

Coincident eigenvalues require special attention.
At $u_n=0$, the shear and bed waves have zero
speed; since $H(0)=0$, their jumps are excluded from
the negative-speed projector.
For a diagonalisable matrix, the interpolating
polynomial is unaffected by the value assigned
to divided differences over coincident nodes;
these are set to zero.
To avoid ill-conditioned divided differences,
eigenvalues separated by less than
$10^{-9}(|\hat u_n|+\hat c)$ are replaced by
their mean, which is set to zero if its
magnitude is below the same tolerance.
This prevents spurious intermediate states
when two numerically close eigenvalues
lie on opposite sides of zero.

In the absence of sediment transport,
$\hat\psi_n=0$, we use
\[
\Q_n^*
=
(\hat h,\hat q_n,\hat q_t,z_{int})^T,
\]
as in \eqref{eq:notransport}.

\item \emph{Fluctuations.}
The fluctuations are computed using
\eqref{eq:fluct_final}, with the normal
flux $\mathbf{F}(\Q_n)$ and the
non-conservative bed-slope term acting
only on the normal momentum component.
The sonic-point
correction \eqref{eq:sonicfix} is applied
in the normal direction.
The resulting fluctuations are rotated
back to Cartesian coordinates using
$\mathbf{T}^{-1}$.

\end{enumerate}

HLRS computes the coupled characteristic speeds once per interface, 
at the frozen state.
In contrast, DOT evaluates
$|\A_n|\Delta\Q$ at each of the $G$
quadrature points, using the eigenvectors
and their inverse
\citep{DazziFerrari:2026},
or the Newton formulation described in
Section~\ref{sec:results_methods}.
This difference contributes to the lower
computational cost of HLRS
(Section~\ref{sec:results_2d}).

\subsection{The scheme on Cartesian grids}
\label{sec:2d_scheme}

We consider a Cartesian grid with cells
$I_{ij}$ of size $\Delta x\times\Delta y$.
The rotation is the identity at $x$-interfaces
and exchanges the normal and tangential
discharge components at $y$-interfaces,
with the corresponding change of orientation.
The second-order scheme of
Section~\ref{sec:second_order} is extended
in both coordinate directions.
AENO-C reconstruction \eqref{eq:aeno}
is applied to the free-surface elevation
$h+z_b$, the two discharge components,
and the bed elevation.

The reconstructed states at the west, east, south and north faces
of cell $I_{ij}$, denoted by $\Q_{ij}^{W}$, $\Q_{ij}^{E}$,
$\Q_{ij}^{S}$ and $\Q_{ij}^{N}$, are evolved by half a time step.
Their common cell-averaged time derivative is approximated by
\[
\partial_t\Q \simeq
-\frac{1}{\Delta x}
\mathbf{D}_x\left(\Q_{ij}^{W}\to\Q_{ij}^{E}\right)
-\frac{1}{\Delta y}
\mathbf{D}_y\left(\Q_{ij}^{S}\to\Q_{ij}^{N}\right),
\]
where $\mathbf{D}_x$ is the flux-form integral
\eqref{eq:fluxform} with the $x$-flux $\mathbf{F}$,
and $\mathbf{D}_y$ is its counterpart with the
$y$-flux $\mathbf{G}$.

The fully discrete scheme reads
\begin{equation}\label{eq:update2d}
\begin{aligned}
\Q_{ij}^{n+1}
=\Q_{ij}^n
&-\frac{\Delta t}{\Delta x}
\left[
\mathbf{D}^+_{i-\frac12,j}
+\mathbf{D}^-_{i+\frac12,j}
+\mathbf{D}_x
\left(
\overline{\Q}_{ij}^{W}
\to\overline{\Q}_{ij}^{E}
\right)
\right]
\\
&-\frac{\Delta t}{\Delta y}
\left[
\mathbf{D}^+_{i,j-\frac12}
+\mathbf{D}^-_{i,j+\frac12}
+\mathbf{D}_y
\left(
\overline{\Q}_{ij}^{S}
\to\overline{\Q}_{ij}^{N}
\right)
\right] \,,
\end{aligned}
\end{equation}
where the bar denotes the evolved boundary
values, which also provide the data for
the interface Riemann problems.
As in one dimension, exact flux-form evaluation ensures conservation of water and sediment to machine precision, while the reconstruction and half-step evolution preserve the fully wet lake-at-rest equilibrium.
The time step is computed as
\[
\Delta t=CFL\min_{ij}
\left[
\frac{\Delta x}{|u_{ij}|+c_{ij}},
\frac{\Delta y}{|v_{ij}|+c_{ij}}
\right],
\qquad CFL\leq\frac12.
\]


\section{Numerical results}\label{sec:results}

We assess conservation, well-balancing and accuracy, followed by
tests involving critical flow, discontinuities and sediment
transport thresholds. Two-dimensional tests examine the
computational efficiency of the solver and the evolution of
a conical dune.

The one-dimensional tests use a common numerical framework,
with the methods distinguished as described below.
The test cases are specified in Table~\ref{tab:tests}.
Unless otherwise stated, $g=9.806$~\si{m\,s^{-2}},
$CFL=0.9$, second-order schemes use the AENO-C
reconstruction \eqref{eq:aeno}, and DOT uses three
Gauss points. The Courant number computed using the full eigenvalue spectrum of the coupled system remains below $0.95$ in all numerical tests. 

Errors are measured by the discrete $L_1$ norm,
$L_1(\phi)=\Delta x\sum_i|\phi_i-\phi_i^{ref}|$, where $\phi_i^{ref}$
is the average over cell $i$ of the exact or quasi-exact solution or,
where none is available, of a reference solution computed on a finer
mesh; the sum excludes two cells at each boundary.

\emph{Boundary conditions.}
Unless stated otherwise, zero-gradient boundary conditions are imposed on $h$, $q$ and $z_b$.
For the eroding bump, the upstream discharge is prescribed, while the downstream bed elevation is extrapolated to provide the boundary condition for the incoming morphodynamic wave.
For the steady flow over an eroding bed, in one and two dimensions, the exact solution is imposed in two ghost cells at each boundary.
For the conical dune, the flow is subcritical. At the inflow, we prescribe
$(q_x,q_y)=(q_{in},0)$ and a zero gradient of the bed elevation, so that
sediment enters at approximately the transport capacity of the incoming
flow, and we extrapolate the free-surface elevation. At the outflow, the
free-surface elevation is imposed and the other variables are extrapolated.
The lateral boundaries are walls. The three conditions at the inflow and
the single condition at the outflow match the numbers of incoming
characteristics.

\subsection{Reference methods}\label{sec:results_methods}

The hierarchical linearised Riemann solver (HLRS) is compared
with the following methods.

\emph{DOT.}
The Dumbser--Osher--Toro solver
\citep{DumbserToro:2011JSC}, applied to the
SWEX system by \citet{carraro:2018DOT},
computes the fluctuations as
\begin{equation}\label{eq:dot}
\mathbf{D}^{\mp}_{\ip}
=
\frac{1}{2}
\left[
\mathbf{D}(\Q_L\to\Q_R)
\mp
\sum_{k=1}^{G}
\omega_k
\left|
\A\big(\boldsymbol{\Psi}(s_k)\big)
\right|
\Delta\Q
\right],
\end{equation}
where $\boldsymbol{\Psi}$ is the segment path,
$(s_k,\omega_k)$ are the Gauss--Legendre nodes
and weights, and
$|\A|=\mathbf{R}|\boldsymbol{\Lambda}|\mathbf{R}^{-1}$.

The product $|\A|\Delta\Q$ can also be evaluated
without eigenvectors, using the Newton form
\eqref{eq:newton} with $|\lambda|$ in place of
$H(\lambda)$. We compare implementations using
numerical eigenvectors, analytical eigenvectors
\citep{carraro:2018DOT}, and Newton interpolation
in Section~\ref{sec:results_2d}. Their fluctuations
agree to round-off.

Unlike the original DOT formulation, the first term
of \eqref{eq:dot} is evaluated exactly in flux form,
using \eqref{eq:fluxform}. This preserves water and
sediment conservation. At second order, DOT uses
the same predictor \eqref{eq:evolved} and internal
term \eqref{eq:internal} as HLRS, so that the two
schemes differ only in their interface fluctuations.

\emph{Original DOT.}
We also consider the original quadrature-based formulation
\citep{DumbserToro:2011JSC,carraro:2018DOT,
Siviglia:2022,DazziFerrari:2026}, in which
\[
\mathbf{D}(\Q_L\to\Q_R)
\simeq
\sum_{k=1}^{G}
\omega_k
\A\big(\boldsymbol{\Psi}(s_k)\big)\Delta\Q.
\]
At second order, this is combined with the predictor
\[
\overline{\Q}_i^{L,R}
=
\Q_i^{L,R}
-
\frac{\Delta t}{2}
\A(\Q_i^{L,R})\boldsymbol{\Delta}_i
\]
and the midpoint internal term
\[
\mathbf{D}^{int}_i
=
\A(\overline{\Q}_i)
\boldsymbol{\Delta}_i\Delta x,
\qquad
\overline{\Q}_i
=
\Q_i^n-
\frac{\Delta t}{2}
\A(\Q_i^n)\boldsymbol{\Delta}_i,
\]
as in the ADER implementation of \citet{Siviglia:2022}.
Thus, all non-conservative products are evaluated
through the Jacobian rather than in flux form.

\emph{Average-state linearisation.}
To isolate the role of the hydrodynamic base problem,
we replace the sampled state $\hat{\mathbf U}$ by
the arithmetic mean of the reconstructed states
$\tilde{\mathbf U}_L$ and $\tilde{\mathbf U}_R$.
The resulting method is a linearised solver without
entropy fix, analogous to the scalar approximation
of Section~\ref{sec:burgers_scheme}.

\subsection{Conservation, lake at rest and order of accuracy}
\label{sec:results_verification}

\emph{Conservation.}
We first examine conservation using two dam-break problems: the test of \citet{Zhu_Dodd_2018}, involving discontinuities in water depth and bed elevation, and a dam break over an initially flat bed. The initial conditions and parameters are given in Table~\ref{tab:tests}. Table~\ref{tab:conservation} reports the relative changes in water and sediment volumes before the waves reach the boundaries.

With interface fluctuations, predictor and internal
term evaluated in flux form, HLRS and DOT conserve
both quantities to round-off at first and second order.
In the original DOT formulation, quadrature of
the central fluctuation introduces a sediment
conservation error because the physical fluxes
are not polynomial along the path.
At first order, one-point quadrature gives an error
of several percent of the mobilised sediment volume.
Three-point quadrature reduces, but does not eliminate,
the error.

At second order, the predictor and midpoint
internal term of original DOT do not telescope.
The resulting water-volume error is approximately
$1.5\%$, while the sediment error reaches
$5$--$8\%$.
The errors arise mainly from these second-order
contributions: if the predictor and internal term
are evaluated in flux form while retaining
quadrature of the interface fluctuations, water
is conserved to round-off and the sediment errors
are reduced to $-2.3\times10^{-4}$ and
$-8.8\times10^{-4}$ in the two tests.

\begin{table}[tbp]
\centering
\caption{Relative changes in water volume,
$\varepsilon_w=\Delta V_w/V_w$, and sediment volume,
$\varepsilon_s=\Delta V_s/
\int|z_b(x,T)-z_b(x,0)|\,dx$,
where $\Delta V=V(T)-V(0)$ and
$V=\Delta x\sum_i h_i$ or
$\Delta x\sum_i z_{b,i}$.
Results at the final time with $M=200$, before
the waves reach the boundaries
(Table~\ref{tab:tests}; ZD2018: $\psi\le0.10$;
dam break: $\psi\le0.5$).
Flux form: exact evaluation of fluctuations,
predictor and internal term.
Quadrature: original DOT.
Fluct.\ only: DOT with interface fluctuations
evaluated by quadrature and the other terms in
flux form.
Values below $10^{-14}$ are round-off;
--: not computed.}
\label{tab:conservation}
\small
\begin{tabular}{lllccccc}
\hline
 & & &
\multicolumn{2}{c}{Flux form} &
\multicolumn{2}{c}{Quadrature (original DOT)} &
Fluct.\ only\\
\cline{4-5}\cline{6-7}\cline{8-8}
Test & Order & & HLRS & DOT & $G=1$ & $G=3$ & $G=3$\\
\hline
ZD2018 & 1 & $\varepsilon_w$
& $<10^{-14}$ & $<10^{-14}$
& $<10^{-14}$ & $<10^{-14}$ & $<10^{-14}$\\
& & $\varepsilon_s$
& $<10^{-14}$ & $<10^{-14}$
& $+2.5\times10^{-2}$ & $-1.4\times10^{-4}$
& $-1.4\times10^{-4}$\\
& 2 & $\varepsilon_w$
& $<10^{-14}$ & $<10^{-14}$
& -- & $-1.6\times10^{-2}$ & $<10^{-14}$\\
& & $\varepsilon_s$
& $<10^{-14}$ & $<10^{-14}$
& -- & $-4.6\times10^{-2}$ & $-2.3\times10^{-4}$\\
\hline
Dam break & 1 & $\varepsilon_w$
& $<10^{-14}$ & $<10^{-14}$
& $<10^{-14}$ & $<10^{-14}$ & $<10^{-14}$\\
& & $\varepsilon_s$
& $<10^{-14}$ & $<10^{-14}$
& $+5.6\times10^{-2}$ & $-5.0\times10^{-4}$
& $-5.0\times10^{-4}$\\
& 2 & $\varepsilon_w$
& $<10^{-14}$ & $<10^{-14}$
& -- & $-1.5\times10^{-2}$ & $<10^{-14}$\\
& & $\varepsilon_s$
& $<10^{-14}$ & $<10^{-14}$
& -- & $-8.1\times10^{-2}$ & $-8.8\times10^{-4}$\\
\hline
\end{tabular}
\end{table}

\emph{Lake at rest.}
We consider two lakes with a constant free-surface
elevation of $1$~m, using $M=200$ cells.

The first has a smooth bed,
$z_b=10^{-3}\exp(-x^2)$~m, over
$[-10,10]$~m and is simulated to $t=10$~s.
The second has a discontinuous submerged bed
over $[0,1]$~m, consisting of a Gaussian hump
$0.8\exp\{-[(x-0.3)/0.06]^2\}$~m
and two blocks of heights $0.7$~m on
$[0.6,0.7]$~m and $0.3$~m on
$[0.85,0.95]$~m. It is simulated to $t=2$~s.

The closure \eqref{eq:grass} is active, with
$A_g=0.01$ and $m=1.5$ (first lake) or $m=3$
(second lake), so spurious flow would also
produce bed motion.
For HLRS and DOT, at both orders, the discharge
remains below $10^{-13}$~\si{m^2\,s^{-1}},
and the free-surface deviation is less than
$5\times10^{-14}$~m.

\emph{Order of accuracy.}
Convergence is measured using the solution of
\citet{Berthon2012}, a steady flow over a bed
lowered uniformly in time (Table~\ref{tab:berthon}).

Both HLRS and DOT approach second-order accuracy.
Their second-order solutions agree to seven
significant digits. For smooth solutions,
the interface jumps are $O(\Delta x^2)$, and
the differences between their fluctuations
become negligible.
At first order both schemes converge with order
one, with $L_1$ errors in $h$ of
$9.0\times10^{-5}$ and $8.9\times10^{-5}$
for HLRS and DOT, respectively, at $M=800$.

\begin{table}[tbp]
\centering
\caption{Steady flow over an eroding bed
\citep{Berthon2012}
(Table~\ref{tab:tests};
$0.015\le\psi\le0.12$).
$L_1$ errors in $h$ and $z_b$ at $t=7$~s
and experimental orders of convergence (EOC)
at second order.
HLRS and DOT errors coincide to the digits
shown; the relative difference between
their solutions is below $10^{-7}$.}
\label{tab:berthon}
\small
\begin{tabular}{rcccc}
\hline
$M$ & $L_1(h)$ & EOC & $L_1(z_b)$ & EOC\\
\hline
 50 & $7.66\times10^{-5}$ & --   & $2.00\times10^{-5}$ & --\\
100 & $2.68\times10^{-5}$ & 1.52 & $8.55\times10^{-6}$ & 1.23\\
200 & $7.86\times10^{-6}$ & 1.77 & $2.67\times10^{-6}$ & 1.68\\
400 & $2.12\times10^{-6}$ & 1.89 & $7.39\times10^{-7}$ & 1.85\\
800 & $5.51\times10^{-7}$ & 1.94 & $1.94\times10^{-7}$ & 1.93\\
\hline
\end{tabular}
\end{table}

\subsection{Small bed perturbations near critical flow}
\label{sec:results_hump}

\begin{figure}[tbp]
\centering
\includegraphics[width=\columnwidth]{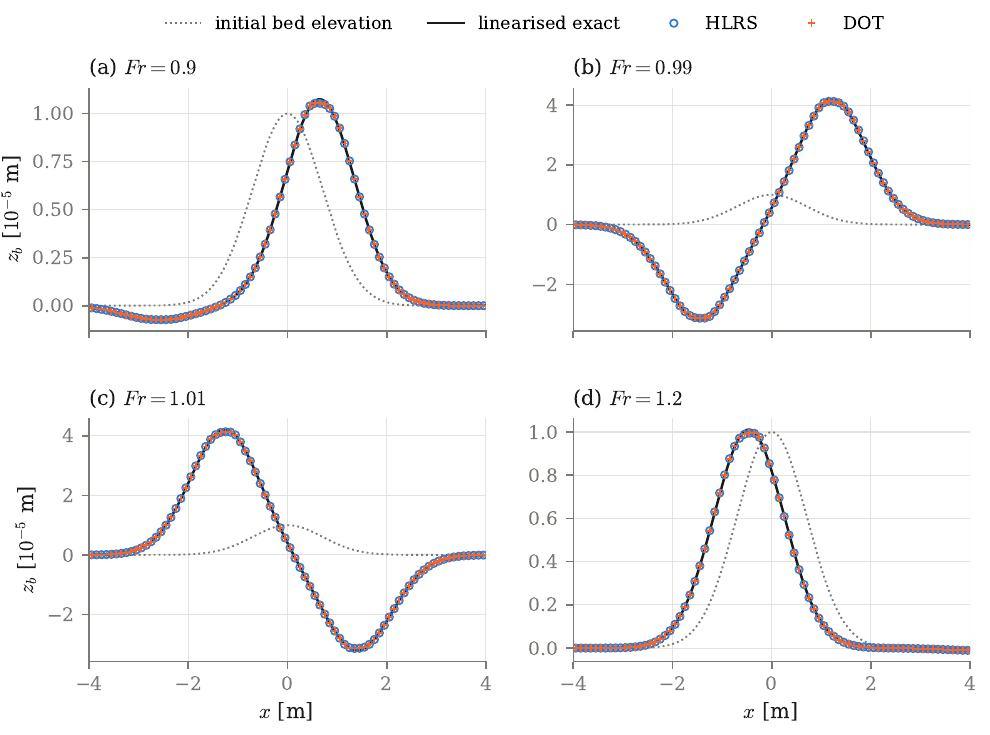}
\caption{Small bed perturbations near critical
flow (Table~\ref{tab:tests};
$\psi=10^{-2}$ in the undisturbed flow).
Bed elevation at $t=6$~s for
(a) $Fr=0.9$, (b) $Fr=0.99$,
(c) $Fr=1.01$ and (d) $Fr=1.2$.
Second order, $M=200$.
Lines show the exact solution of the
problem linearised about the undisturbed state.}
\label{fig:hump}
\end{figure}

We consider the evolution of a Gaussian bed hump
of amplitude $10^{-5}$~m in a steady flow, with a
power-law bedload closure that includes a threshold
velocity (Table~\ref{tab:tests}).
The undisturbed transport parameter is
$\psi=10^{-2}$, and four Froude numbers are
examined: $Fr=0.9$, $0.99$, $1.01$ and $1.2$
(Fig.~\ref{fig:hump}).
The test extends that of \citet{Siviglia:2022}.
The perturbation is sufficiently small for
the linear approximation to apply, and the
reference is the exact solution of the system
linearised about the undisturbed state
\citep{Lyn:2002,Canestrelli:2009}.
At $Fr=0.9$ and $1.2$, the perturbation
propagates mainly as a single bed wave,
downstream in subcritical flow and upstream
in supercritical flow. Its speed is that
of the slow eigenvalue, respectively
$\lambda_2$ and $\lambda_1$.
At $Fr=0.9$, a weak upstream-propagating
scour is also visible.
Near critical flow, the hump splits into
two slow waves travelling in opposite directions,
as predicted by \citet{Lyn:2002}.
Their speeds are close to
$\mp c\sqrt{\psi/2}$ \eqref{eq:critical},
and their amplitudes reach approximately
four times that of the initial perturbation.

Both HLRS and DOT reproduce the propagation and interaction of the morphodynamic waves across the four flow regimes, with nearly identical numerical solutions. Near critical conditions ($Fr=0.99$ and $1.01$), the relative $L_1$ error in bed elevation, normalised by the initial hump volume, decreases from approximately $0.65$ at first order to $0.05$ at second order. The agreement with DOT shows that the hierarchical construction retains comparable accuracy even where hydrodynamic and morphodynamic waves interact strongly.

\subsection{Riemann problems with exact and quasi-exact solutions}
\label{sec:results_rp}

\begin{figure}[tbp]
\centering
\includegraphics[width=\columnwidth]{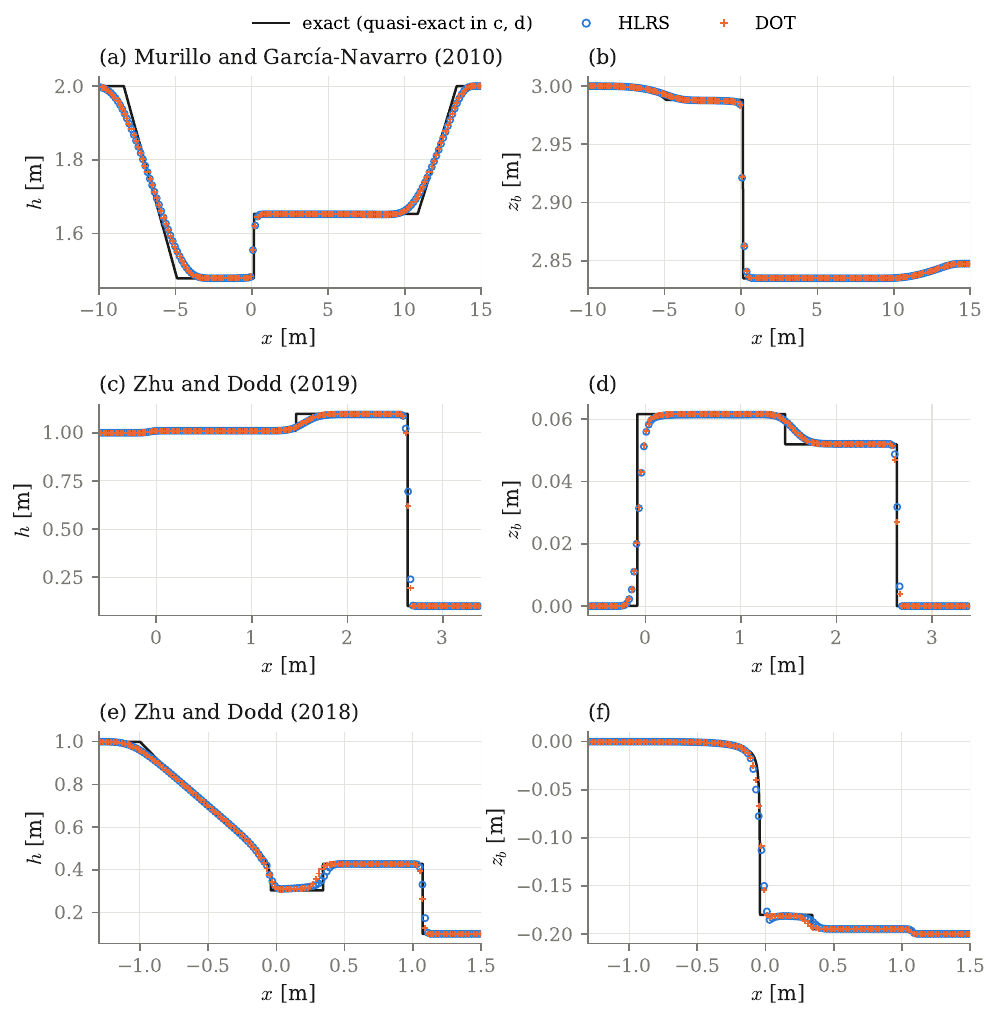}
\caption{Riemann problems with exact or
quasi-exact solutions (Table~\ref{tab:tests}),
first order, $M=200$.
Depth (left) and bed elevation (right).
(a,b) \citet{murillo:2010}, $\psi\le0.071$;
(c,d) \citet{Zhu_Dodd_2019}, $\psi\le0.19$;
(e,f) \citet{Zhu_Dodd_2018}, $\psi\le0.10$.}
\label{fig:rp}
\end{figure}

Figure~\ref{fig:rp} compares first-order
solutions of three Riemann problems.
Using first order isolates the effect
of the Riemann solver from that of the
spatial reconstruction.

The first problem, from \citet{murillo:2010},
involves subcritical flow.
The second, from \citet{Zhu_Dodd_2019},
is a dam break over an initially flat bed,
with a supercritical left state and a
quasi-exact reference solution.
The third, from \citet{Zhu_Dodd_2018},
is a dam break over a bed step, with a
rarefaction crossing critical conditions.

\begin{figure}[tbp]
\centering
\includegraphics[width=\columnwidth]{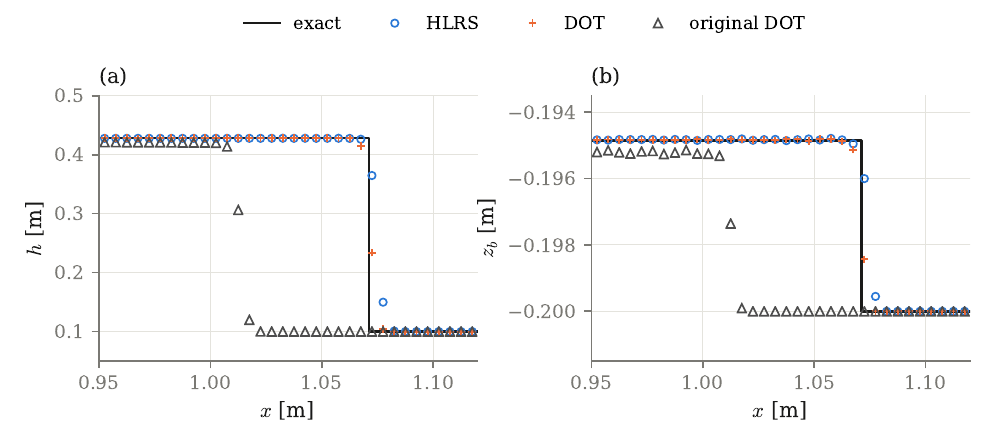}
\caption{Riemann problem of
\citet{Zhu_Dodd_2018}
(Table~\ref{tab:tests}; $\psi\le0.10$),
second order, $M=800$.
Detail of the front at $t=0.3193$~s:
(a) depth and (b) bed elevation.
DOT uses fluctuations, predictor and
internal term in flux form.
Original DOT uses quadrature for the fluctuations,
the predictor
$-\frac{\Delta t}{2}
\A(\Q_i^{L,R})\boldsymbol{\Delta}_i$,
and the midpoint internal term, as in
\citet{Siviglia:2022}
(Section~\ref{sec:results_methods}).}
\label{fig:zd2018}
\end{figure}

HLRS and DOT produce similar results.
The $L_1$ errors in $h$ are $0.314$ and
$0.312$ for the first problem, and $0.024$
and $0.022$ for the third. For the second,
HLRS is more diffusive at the shock, with
errors of $0.027$ and $0.021$.
At second order, the problem of
\citet{Zhu_Dodd_2018} illustrates the effect
of conservation on the front position
(Fig.~\ref{fig:zd2018}).
With all contributions evaluated in flux form,
HLRS and DOT reproduce the exact front position
within three cells. Their $L_1$ errors in $h$
are both $3.0\times10^{-3}$ at $M=800$.
The original DOT implementation instead places
the front at approximately $x=1.01$~m,
compared with the exact $1.071$~m, and
predicts a lower bed behind it.
Its $L_1$ error in $h$ is
$3.0\times10^{-2}$, ten times larger.

A similar incorrect shock speed and strength
were reported for this problem by
\citet{Siviglia:2022} and interpreted as an
example of the difficulty of capturing shocks
in non-conservative systems.
The present comparison traces the discrepancy to
the conservation errors of that implementation,
mainly to its second-order predictor and internal
term: with these evaluated in flux form and
quadrature kept for the interface fluctuations
(the last column of Table~\ref{tab:conservation}),
the front at $M=200$ is at $1.08$~m, as for DOT
and HLRS, whereas original DOT places it at
$1.00$~m.
Conservation of water and sediment does not,
however, uniquely determine the momentum jump
across a bed discontinuity, which also depends
on the selected non-conservative path.

\subsection{Transonic rarefaction: a transcritical dam break}
\label{sec:results_transcritical}
\begin{figure}[tbp]
\centering
\includegraphics[width=\columnwidth]{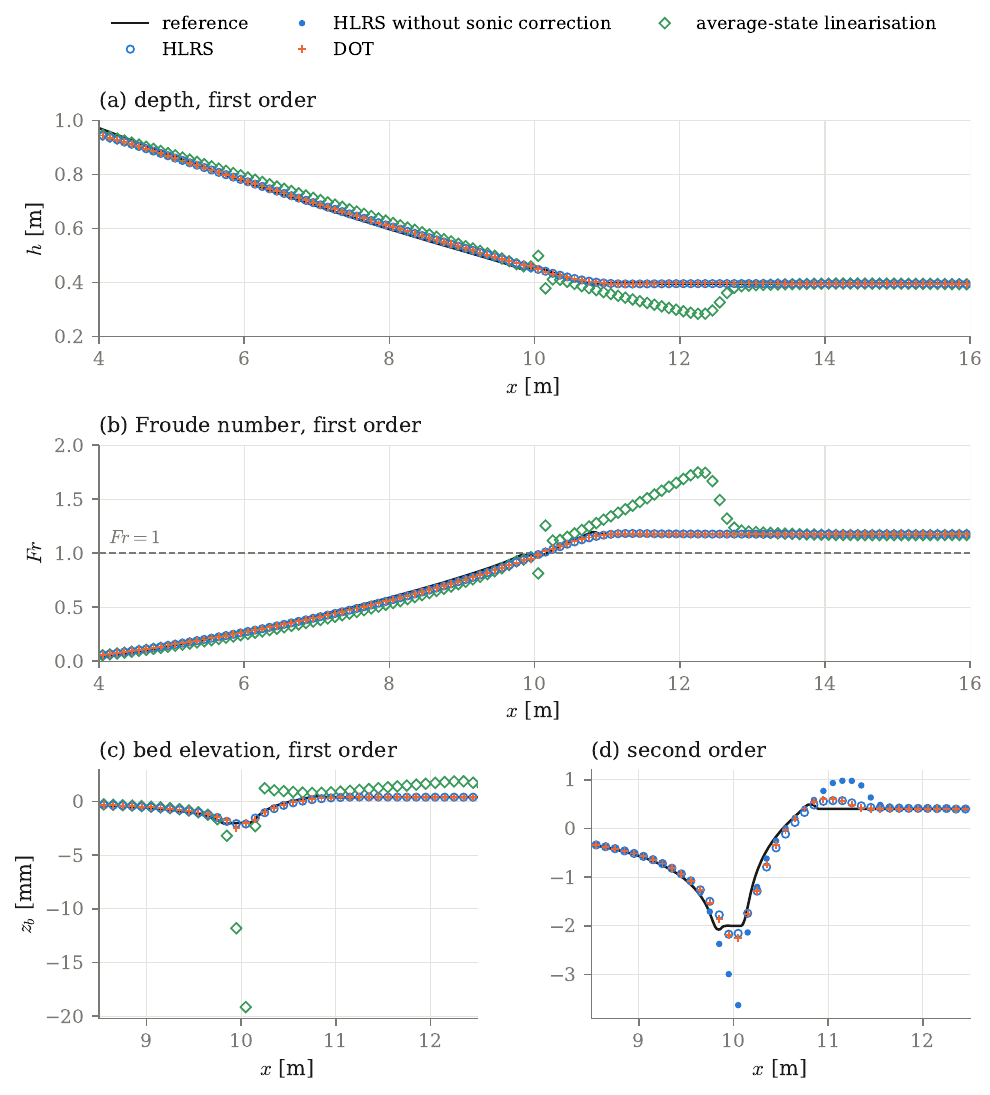}
\caption{Transcritical dam break
(Table~\ref{tab:tests};
$\psi\le4.2\times10^{-3}$)
at $t=2$~s, $M=200$.
(a) Depth, (b) Froude number and
(c) bed elevation at first order;
(d) bed elevation at second order.
Reference: DOT, second order, $M=1600$.}
\label{fig:transcritical}
\end{figure}

We consider a dam break over an initially flat bed, with water depths $h_L=1$~m and $h_R=0.1$~m on either side of the dam at $x=10$~m. The water is initially at rest. The resulting flow develops a transonic rarefaction, with the Froude number increasing from zero upstream to a maximum of $1.19$ downstream. The sonic point ($Fr=1$) remains at the initial dam location (Fig.~\ref{fig:transcritical}b).
Sediment transport is weak:
$\psi\le4.2\times10^{-3}$.

This test examines the selection of the
linearisation state and the sonic-point
correction.
At first order, average-state linearisation
produces an expansion shock at the dam,
followed by a spurious supercritical region
with $Fr$ up to $1.75$
(Fig.~\ref{fig:transcritical}a,b).
The associated erosion reaches $19$~mm,
compared with $2.1$~mm in the reference
solution (Fig.~\ref{fig:transcritical}c).

Sampling the frozen state from the base
Riemann problem removes the expansion shock.
Without the sonic-point correction, however,
a local defect remains near the sonic point,
affecting two or three cells, with an erosion of
$3.5$~mm at first order and $3.6$~mm at second
order (Fig.~\ref{fig:transcritical}d).
The defect also occurs when the base Riemann
problem is solved exactly; under mesh refinement,
the $L_1$ error in $z_b$ remains two to three times
that obtained with the correction (Table~\ref{tab:glitch}).
The defect arises because, near the sonic point, the two slow eigenvectors become nearly parallel and the local linearised Riemann problem fails to reproduce the discharge generated by the nonlinear rarefaction (\ref{app:critical}).

The sonic-point correction \eqref{eq:sonicfix}
removes the defect. With the correction, the
second-order $L_1$ error in $z_b$ decreases with
order $1.1$--$1.3$, consistent with the presence
of a shock, and the erosion is $2.1$~mm at first
order and $2.2$~mm at second order
($2.07$~mm for $M=1600$), compared with $2.5$ and
$2.3$~mm for DOT.
At $M=200$, the $L_1$ errors in $z_b$
are $3.7\times10^{-4}$ and
$4.0\times10^{-4}$ for HLRS at first
and second order, compared with
$3.9\times10^{-4}$ and
$3.5\times10^{-4}$ for DOT.
Without the correction, the errors
increase to $7.7\times10^{-4}$ and
$8.5\times10^{-4}$.
At second order, reconstruction reduces
but does not eliminate the expansion shock
of average-state linearisation.
The erosion remains approximately $10$~mm,
with an $L_1$ error of $3.2\times10^{-3}$.

\begin{table}[tbp]
\centering
\caption{Transcritical dam break at second order:
$L_1$ and maximum errors in $z_b$ and erosion
at the dam, without and with the sonic-point
correction \eqref{eq:sonicfix}.
Reference: DOT, second order, $M=1600$,
with an erosion of $2.08$~mm.}
\label{tab:glitch}
\small
\begin{tabular}{rcccccc}
\hline
&
\multicolumn{3}{c}{Without correction} &
\multicolumn{3}{c}{With correction}\\
\cline{2-4}\cline{5-7}
$M$ &
$L_1(z_b)$ [\si{m^2}] &
$L_\infty(z_b)$ [mm] &
erosion [mm] &
$L_1(z_b)$ [\si{m^2}] &
$L_\infty(z_b)$ [mm] &
erosion [mm]\\
\hline
200 &
$8.5\times10^{-4}$ & 1.63 & 3.63 &
$4.0\times10^{-4}$ & 0.40 & 2.17\\
400 &
$4.5\times10^{-4}$ & 0.79 & 2.79 &
$1.9\times10^{-4}$ & 0.22 & 2.22\\
800 &
$2.3\times10^{-4}$ & 0.52 & 2.53 &
$7.7\times10^{-5}$ & 0.11 & 2.11\\
1600 &
-- & -- & 2.39 &
-- & -- & 2.07\\
\hline
\end{tabular}
\end{table}

\subsection{Erosion of a bump under transcritical flow}
\label{sec:results_sill}

Critical flow frequently occurs over riffles,
steps and sills in mountain rivers \citep{Grant1997}.
Unlike the dam break considered above, the flow
over a bump is quasi-steady, and the critical
section moves with the evolving bed. We extend the fixed-bed benchmark of
\citet{Goutal:1997} to an erodible parabolic
bump of fine gravel, $d=2$~cm, with the closure
of \citet{Meyer:1948}, \eqref{eq:mpm}
(Table~\ref{tab:tests}).
The initial condition is the steady fixed-bed
solution, with critical flow at the crest,
$Fr=0.48$ upstream and $Fr=1.89$ downstream.
The test combines a threshold for sediment
motion, an explicit depth dependence of the
closure and a moving critical section.
Where the threshold for sediment motion is not exceeded, the solver recovers the zero-transport branch \eqref{eq:notransport}. Otherwise, the coupled eigenvalues are approximated using the fast-root expansion and quadratic deflation described in \ref{app:cardano}. The hierarchical construction remains unchanged.
The test is idealised: the shear stress in the
transport formula follows Manning's relation, while
friction is omitted from the momentum equation, since
the aim is to examine sediment mobility and
transcritical coupling rather than the complete
hydraulics of a bump.

\begin{figure}[tbp]
\centering
\includegraphics[width=\columnwidth]{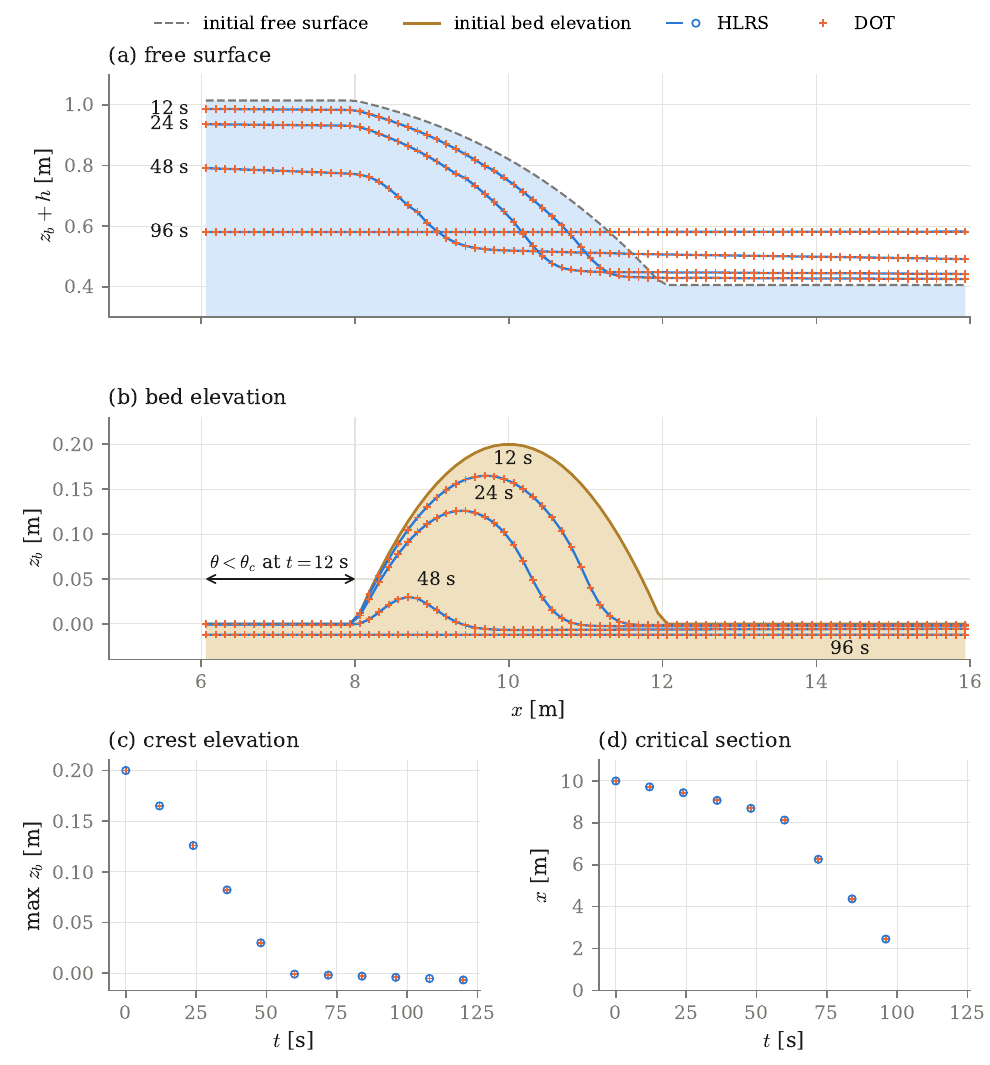}
\caption{Erosion of a bump under
transcritical flow (Table~\ref{tab:tests};
closure \eqref{eq:mpm} with $d=2$~cm;
$\psi\le0.035$, with $\psi=0$ where
$\theta<\theta_c$).
Second order, $M=200$.
(a) Free surface and (b) bed elevation at
$t=12$, $24$, $48$ and $96$~s
(lines: HLRS).
(c) Crest elevation and (d) position
of the critical section, obtained from
snapshots every 12~s.}
\label{fig:sill}
\end{figure}

Initially, sediment moves only on the bump,
downstream of the section where the Shields
parameter exceeds its critical value
(Fig.~\ref{fig:sill}b). The bump is eroded on both
faces, more rapidly on the lee side, where $\psi$
reaches $0.035$, and between $t=12$ and $24$~s
sediment transport becomes active throughout the
channel. The crest lowers and migrates upstream,
and the critical section follows it
(Fig.~\ref{fig:sill}c,d), consistent with
quasi-steady transcritical flow, for which $Fr=1$
requires $\partial_x z_b=0$. The bump becomes nearly
flat at $t\simeq55$~s; the critical section then
propagates upstream at about $0.16$~\si{m\,s^{-1}}
and leaves the domain at $t\simeq110$~s, and the
flow approaches a nearly uniform state with
$1.04\le Fr\le1.09$.
HLRS and DOT give indistinguishable results
throughout the evolution: their bed profiles
differ by less than $3\times10^{-4}$~m,
compared with a total bed change of $0.2$~m.

With the Grass closure \eqref{eq:grass}, the
evolution is slower and the bump is flattened at
$t\simeq165$~s. HLRS and DOT bed profiles differ
by less than $2\times10^{-4}$~m, and their $L_1$
errors relative to a reference solution (DOT,
second order, $M=800$) differ by less than $0.5\%$.
For this quasi-steady problem the sonic-point
correction is inactive and the choice of
linearisation state has little effect: with
average-state linearisation the error changes by
less than $2\%$.

\subsection{Two dimensions: efficiency and evolution of a conical dune}
\label{sec:results_2d}

The two-dimensional scheme of Section~\ref{sec:2d}
is implemented in Julia on Cartesian grids. All two-dimensional simulations use $\mathrm{CFL}=0.45$. 
Computing times refer to the time loop on one core
of an Intel Core i7-10510U processor (Julia 1.11.5),
after a warm-up run that excludes compilation.
Each value is the minimum over six (first order) or
nine (second order) interleaved repetitions; the two
fastest repetitions agree within $9\%$ on meshes of
$100^2$ cells and more, and within $17\%$ on all meshes.
All methods use the eigenvalue formulas of
\ref{app:cardano}, except DOT with numerical
eigenvectors, which uses LAPACK eigen-decomposition.

\emph{Efficiency.}
We use the analytical solution of \citet{Berthon2012} for steady
flow over an eroding bed, with the flow oriented at $30^\circ$ to
the $x$-axis on a $5\,\mathrm{m}\times 5\,\mathrm{m}$ Cartesian
domain. The one-dimensional profiles are evaluated along the
streamwise coordinate $\xi=x\cos 30^\circ+y\sin 30^\circ$.
The water depth and discharge remain steady, while the downstream
increase in bedload flux lowers the bed uniformly at
$0.005\,\mathrm{m\,s^{-1}}$. The rotation gives non-zero discharge
components in both grid directions while retaining an exact solution
for the bed elevation. The analytical solution is prescribed in the
ghost cells (Table~\ref{tab:tests}).

\begin{figure}[tbp]
\centering
\includegraphics[width=0.85\columnwidth]{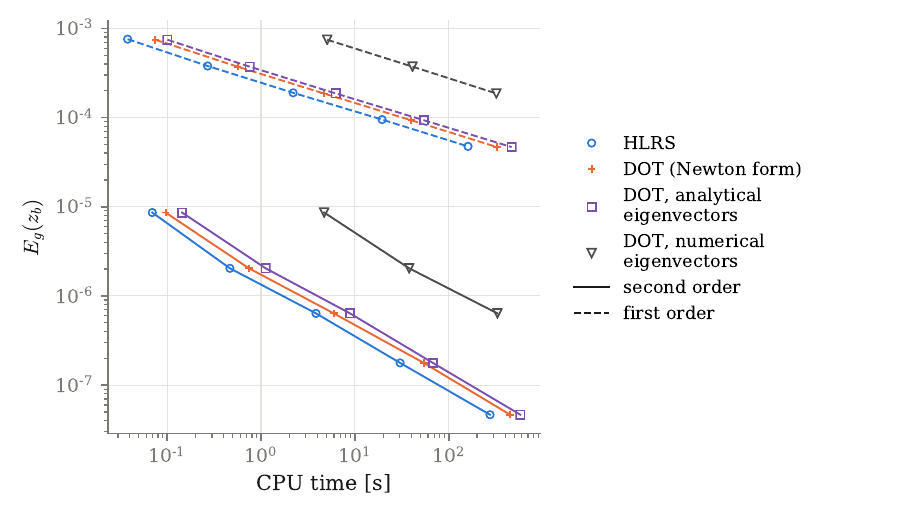}
\caption{Rotated steady-flow test (Table~\ref{tab:tests},
$0.015\le\psi\le0.11$). Global relative bed-elevation error
$E_g(z_b)$ \citep{Vanzo:2016} at $t=3.5$~s versus computing time for
the time loop on one CPU core (Julia~1.11.5). Meshes range from
$25^2$ to $400^2$ cells. Dashed and solid lines denote first- and
second-order results, respectively. All DOT implementations use three
Gauss points, with $|\A|\Delta\Q$ evaluated by Newton interpolation
or using analytical or numerical eigenvectors.}
\label{fig:efficiency}
\end{figure}

Following \citet{Vanzo:2016}, we compare the bed-elevation error at
$t=3.5$~s with the computing time on successively refined meshes
(Fig.~\ref{fig:efficiency}).
All four solvers give the same errors on each mesh,
so the differences in efficiency arise from the
computational cost.
At a given bed-elevation error, the three-point DOT solver with Newton
evaluation of $|\A|\Delta\Q$ requires $1.6$--$1.8$ times the computing
time of HLRS at second order and about twice its computing time at first
order in our single-core Julia implementation. With analytical eigenvectors,
the corresponding ratios are $2.2$--$2.4$ and $2.6$--$2.7$. With numerical
eigenvectors, the ratios range from $80$ to $145$.
The difference in cost arises from the work done at each interface:
at each interface HLRS requires the explicit TRRS,
one evaluation of the bedload closure and its
derivatives, the eigenvalues and three matrix--vector
products \eqref{eq:newton4}, whereas DOT evaluates
the eigenstructure, or $|\A|\Delta\Q$, at each of
the $G=3$ quadrature points used for robustness
\citep{DumbserToro:2011JSC,carraro:2018DOT,DazziFerrari:2026}.

\begin{figure}[tbp]
\centering
\includegraphics[width=\columnwidth]{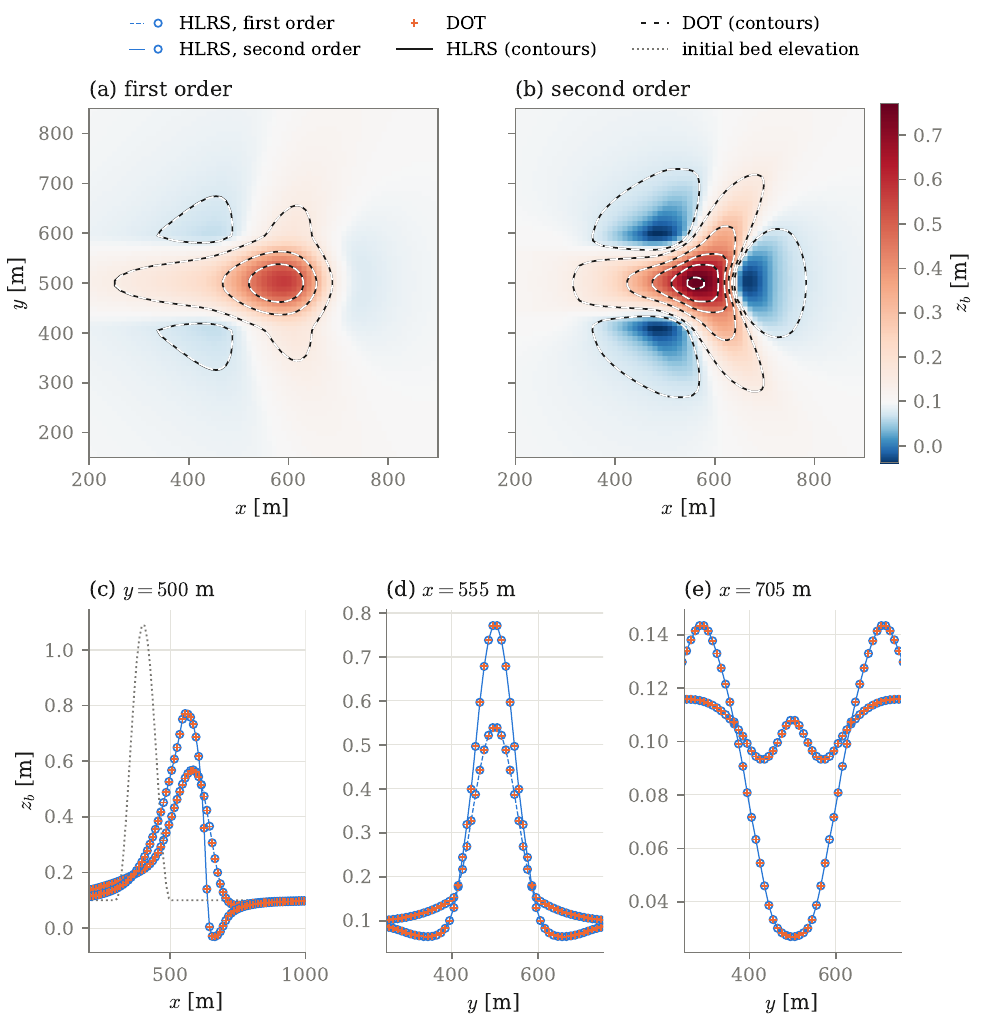}
\caption{Evolution of a conical dune
(Table~\ref{tab:tests};
$\psi\simeq5\times10^{-4}$),
$100\times100$ cells, at $t=100$~h.
(a,b) Plan view of bed elevation
at first and second order:
colours and solid contours, HLRS;
white dashed contours, DOT.
The colour scale is centred on the
undisturbed bed elevation, $0.1$~m
(red, deposition; blue, scour), with
separate scales above and below it;
contours at $0.08$~m (scour) and
$0.15$--$0.75$~m.
(c) Longitudinal profile along
$y=500$~m.
(d,e) Transverse profiles through
the crest of the second-order solution
and 150~m downstream.}
\label{fig:dune}
\end{figure}

\emph{Conical dune.}
We simulate the evolution of a conical dune under weakly coupled subcritical flow \citep{Hudson2005a,Siviglia:2013,DazziFerrari:2026}. The computational domain is discretised into $100\times100$ cells of size 10~m, and the initial hydrodynamic conditions correspond to the steady fixed-bed solution  (Table~\ref{tab:tests}).
The dune migrates downstream and develops the
star-shaped pattern reported in previous studies
(Fig.~\ref{fig:dune}).
At $t=100$~h, the crest elevation is $0.57$~m at first
order and $0.77$~m at second order.
The second-order solution also develops scour,
lowering the bed to $-0.04$~m on both flanks of the
dune and to $-0.03$~m downstream of the crest.
At first order the lateral scour is shallower,
with a minimum bed elevation of $0.07$~m.

At $t=100$~h, the maximum difference in bed elevation between HLRS
and DOT is below $1.7\times10^{-3}$~m at first order and
$8.5\times10^{-5}$~m at second order, compared with an overall bed
change of approximately $0.9$~m. Both solutions preserve symmetry
about $y=500$~m. Computing times were measured over the first 5~h of
simulated evolution. Over this interval, three-point DOT required
approximately $2.1$ times the computing time of HLRS at first order
and $1.6$ times at second order.

\FloatBarrier
\section{Conclusions}\label{sec:conclusions}

We have presented a hierarchical linearised Riemann solver (HLRS) for the
shallow-water--Exner system. 
In HLRS, the fixed-bed Riemann solution selects a single state at which
the coupled system is linearised, and the intermediate state follows from
the eigenvalues of the coupled system at that state, without eigenvectors.
DOT, by contrast, requires the full eigenstructure at each quadrature point
along the path. In the tests, this gives results comparable to those of DOT at lower
cost, with about $40\%$ less computing time for the same second-order accuracy in
two dimensions. The flux-form evaluation of the fluctuations, which conserves water
and sediment to machine precision, is not specific to HLRS: applied to the second-order DOT
scheme, it recovers the front position in the mobile-bed dam break for which the
implementation of \citet{Siviglia:2022} gave an incorrect front speed.

Near critical flow, the linearised problem is reliable only for jumps
that are small compared with the separation of the two slow eigenvalues,
which vanishes as sediment transport weakens (\ref{app:critical}); this
limitation does not affect the present tests. A more robust treatment of
large jumps and of wet--dry fronts is left for future work.
The closed-form eigenvalues and compact stencil make HLRS suited to GPU
computing and to long-term simulations of river bars
\citep{Colombini1987,Tritthart2024}. The hierarchical construction may
also extend to other systems in which fast waves with a well-established
Riemann solver are coupled to slow waves, such as active-layer models of
mixed-size sediment transport \citep{Stecca2014,Stecca2016}.

\section*{Acknowledgements}
AS acknowledges support from the Italian Ministry of
Universities and Research (MUR) through
the DICAM‐EXC project Departments of
Excellence 2023–2027 (Grant L232/2016).

\appendix

\section{Eigenvalues}\label{app:cardano}
For a general closure $q_b = q_b(h, q)$ the third row of $\A$ in \eqref{eq:sve_qlin} is
$(\psi_h, \psi_q, 0)$, with $\psi_h = \partial q_b/\partial h$ and $\psi_q = \partial q_b/\partial q$,
and the characteristic polynomial is
\begin{equation}\label{eq:charpol_general}
\lambda^3 - 2u\,\lambda^2 + \left[u^2 - c^2\left(1 + \psi_q\right)\right]\lambda - c^2\psi_h = 0 \,,
\end{equation}
which reduces to \eqref{eq:charpol} for closures that depend only on the velocity, such as
\eqref{eq:grass}, for which $\psi_q = \psi$ and $\psi_h = -u\psi$; for the formula of
\citet{Meyer:1948} \eqref{eq:mpm}, instead, $\psi_h = -\frac{7}{6}\,u\,\psi_q$. Its roots can be written in
closed form with Cardano's method \citep{ValianiCaleffi2008,carraro:2018DOT}. With
\begin{equation}\label{eq:cardano_k}
k_1 = 3 + Fr^2 + 3\psi_q \,, \qquad
k_2 = -2\,Fr^3 + 18\,Fr\left(1 + \psi_q\right) + 27\,\frac{\psi_h}{c} \,, \qquad
\phi = \arccos\left(\frac{k_2}{\sqrt{4k_1^3}}\right) ,
\end{equation}
the three eigenvalues, ordered as $\lambda_1 \le \lambda_2 \le \lambda_3$, are
\begin{equation}\label{eq:cardano_lambda}
\frac{\lambda_{1,2}}{c} = \frac{2}{3}Fr - \frac{2}{3}\sqrt{k_1}\,\cos\left(\frac{\phi}{3} \mp \frac{\pi}{3}\right) , \qquad
\frac{\lambda_{3}}{c} = \frac{2}{3}Fr + \frac{2}{3}\sqrt{k_1}\,\cos\left(\frac{\phi}{3}\right) .
\end{equation}
The roots are real, and the system is hyperbolic, if and only if $k_2^2 \le 4k_1^3$.
For velocity-dependent closures $k_2 = -2\,Fr^3 + 18\,Fr - 9\,Fr\,\psi$. In two space dimensions
the same formulas give the three roots of the cubic factor given in Section~\ref{sec:2d_eig},  with
$u = u_n$, $\psi_q = \psi_n$ and $\psi_h$ replaced by $\psi_h + u_t\psi_t$.

In the numerical computations, we use a closed-form expression that exploits the separation of the fast eigenvalue and avoids the transcendental functions appearing in the trigonometric form of Cardano's solution. For $u \ge 0$ the fast
root $\lambda_3$ lies at a distance of at least $c$ from the other two for every $Fr$, and its
expansion in powers of $\psi$ is therefore regular, unlike those of the slow roots
\eqref{eq:lambdab}. To second order,
\begin{equation}\label{eq:series}
\lambda_3 = u + c + d_1 + d_2 \,, \qquad
d_1 = \frac{c}{2}\left(\psi_q + \frac{\psi_h}{u + c}\right) , \qquad
d_2 = \frac{d_1\left[c^2\psi_q - (u + 3c)\,d_1\right]}{2c\,(u + c)} \,,
\end{equation}
which for velocity-dependent closures reads
$\lambda_3/c = 1 + Fr + \psi/[2(1 + Fr)] + (Fr - 1)\,\psi^2/[8(1 + Fr)^3]$; the first-order term
coincides with that of \citet[][eq.~25, with unit acceleration factors]{Carraro:2018}. The two
slow roots then follow from $\lambda_1 + \lambda_2 = 2u - \lambda_3$ and
$\lambda_1\lambda_2 = c^2\psi_h/\lambda_3$ (deflation),
\begin{equation}\label{eq:deflation}
\lambda_{1,2} = \frac{1}{2}\left(S \mp \sqrt{S^2 - 4P}\right) , \qquad
S = 2u - \lambda_3 \,, \quad P = \frac{c^2\psi_h}{\lambda_3} \,,
\end{equation}
where the root of larger modulus is computed first and the other one as $P$ divided by it, to
avoid cancellation. For $u < 0$ the same formulas are applied with $u$ and $\psi_h$ replaced by
$-u$ and $-\psi_h$, and the roots change sign. 
Truncated at $d_1 = d_2 = 0$,
\eqref{eq:deflation} is still a leading-order approximation valid uniformly in $Fr$: for
velocity-dependent closures it reduces to \eqref{eq:lambdab} and $\lambda_{H1} \simeq u - c$
away from critical conditions, and to \eqref{eq:critical} at $Fr = 1$.

\section{Two-rarefaction Riemann solver sampled along $x/t = 0$}\label{app:trrs}
The frozen state of step 2 (Section~\ref{sec:method_base}) is obtained from the
two-rarefaction approximate Riemann solver for the fixed-bed shallow-water equations
\citep{ToroBOOK2009,Toro:2024}, with the reconstructed data
$\tilde{\mathbf{U}}_K = (\tilde h_K, \tilde h_K\tilde u_K)$, $K = L, R$. With
$\tilde c_K = \sqrt{g\tilde h_K}$, the middle state, denoted $\mathbf{U}_{TR}$ to distinguish it from the intermediate state $\Q^*$ of the linearised problem,
$\mathbf{U}_{TR} = (h_{TR}, h_{TR} u_{TR})$ is
\begin{equation}\label{eq:trrs}
c_{TR} = \frac{\tilde c_L + \tilde c_R}{2} + \frac{\tilde u_L - \tilde u_R}{4} \,, \qquad
u_{TR} = \frac{\tilde u_L + \tilde u_R}{2} + \tilde c_L - \tilde c_R \,, \qquad
h_{TR} = \frac{c_{TR}^2}{g} \,.
\end{equation}
The middle state is positive, $c_{TR} > 0$, if and only if the depth positivity condition
$\tilde u_R - \tilde u_L < 2(\tilde c_L + \tilde c_R)$ holds; otherwise, or if one of the
reconstructed depths vanishes, the exact solution, which contains a dry region and is
explicit \citep{Toro:2024}, is sampled instead, so that $\hat h \ge 0$ in all cases.

The solution is sampled along $x/t = 0$ as follows. If $u_{TR} \ge 0$ the left wave is
considered. If $c_{TR} \le \tilde c_L$ it is a rarefaction, and
\begin{equation}\label{eq:sampling_raref}
\hat{\mathbf{U}} =
\begin{cases}
\tilde{\mathbf{U}}_L & \text{if } \tilde u_L - \tilde c_L \ge 0 \,, \\[2pt]
\left(\hat h, \hat h\hat u\right) \text{ with } \hat u = \sqrt{g\hat h} = \dfrac{\tilde u_L + 2\tilde c_L}{3}
& \text{if } \tilde u_L - \tilde c_L < 0 < u_{TR} - c_{TR} \,, \\[6pt]
\mathbf{U}_{TR} & \text{otherwise} \,,
\end{cases}
\end{equation}
where the second case is the sonic state of a transonic rarefaction. If $c_{TR} > \tilde c_L$
the left wave is a shock, and $\hat{\mathbf{U}} = \tilde{\mathbf{U}}_L$ if its speed,
estimated as \citep{Toro:2024}
\begin{equation}\label{eq:shock_speed}
s_L = \tilde u_L - \tilde c_L \sqrt{\frac{1}{2}\,\frac{h_{TR}}{\tilde h_L}\left(\frac{h_{TR}}{\tilde h_L} + 1\right)} \,,
\end{equation}
is non-negative, and $\hat{\mathbf{U}} = \mathbf{U}_{TR}$ otherwise. The case $u_{TR} < 0$ is
treated symmetrically with the right wave. The procedure involves no iterations. When the interface lies inside a rarefaction fan, the
sampled state, in particular the sonic state, coincides with that of the exact solution,
whereas a middle state joined to a shock is approximate: for $h_L = 1$~m and $h_R = 0.5$~m at
rest, $h_{TR} = 0.7286$~m against the exact $0.7269$~m.

\section{The linearised Riemann problem near critical conditions}\label{app:critical}
Near critical conditions the linearised problem \eqref{eq:lrp_system} inherits the strong coupling
of the shallow-water--Exner model. For $\hat u \simeq \hat c$ the two slow eigenvalues are given by the expansion
in powers of $\hat\psi^{1/2}$ \eqref{eq:inner}, and are separated by a gap not smaller than
$\hat c\sqrt{2\hat\psi}$ \eqref{eq:critical}: none of them
vanishes, as in the nonlinear model \citep{Colombini2022}, but the corresponding eigenvectors are nearly parallel, and the spectral projector has a large norm,
$\|\hat{\mathbf{P}}^-\| = O(\hat\psi^{-1/2})$. This is a property of the linearised problem, not
of its evaluation: the Newton form \eqref{eq:newton} and the eigenvector form \eqref{eq:lrp} give
the same intermediate state, and the same projector appears in any solver based on the
eigenstructure of $\A$. It has two consequences.

\emph{(i) For a finite jump the intermediate state can be far from the data.} For a uniform
critical flow over a bed step with a flat free surface ($h = 1$~m, $u = \sqrt{g}$, step of
0.2~m, $\hat\psi = 10^{-4}$), \eqref{eq:lrp} gives $h^* = -6.0$~m. The jump $\Q^* - \Q_L$ is
large, but its product with $\hat\A$ remains bounded: for $\hat u > 0$
\begin{equation}\label{eq:fluct_critical}
\hat\A\,(\Q^* - \Q_L) = \hat\A\,\hat{\mathbf{P}}^-\Delta\Q = \hat\lambda_1\,\alpha_1\,\hat{\mathbf{r}}_1 \,,
\end{equation}
where the small eigenvalue, $\hat\lambda_1 = O(\hat\psi^{1/2})$, compensates the large wave
strength, $\alpha_1 = O(\hat\psi^{-1/2})$. The flux form \eqref{eq:fluct_final}, instead, is
evaluated at $\Q^*$ itself, here a state with negative depth. Near critical conditions the
linearised problem is therefore reliable only for jumps whose relative size is small compared with
$\sqrt{2\hat\psi}$, the separation of the two slow eigenvalues normalised by $\hat c$. This situation does not arise in the tests of Section~\ref{sec:results}:
there the intermediate state always has a positive depth and a velocity bounded by the Riemann
invariants of the data, $|u^*| \le \max_{K=L,R}\left(|u_K| + 2c_K\right)$.

\emph{(ii) At the sonic point of the base problem} the slow eigenvectors are close to $(1, 0, 0)$,
and no combination of them can produce the discharge that the rarefaction generates
nonlinearly. In the wet dam break with $h_L = 1$~m and $h_R = 0.1$~m, the base problem gives
$\hat q = 0.928$~\si{m^2\,s^{-1}} at the interface, whereas \eqref{eq:lrp} gives $q^* \to 0$ as
$\hat\psi \to 0$ ($q^* = 0.0066$~\si{m^2\,s^{-1}} at $\hat\psi = 10^{-4}$). With the sonic-point
correction \eqref{eq:sonicfix} the mass flux is $0.72$~\si{m^2\,s^{-1}} for all
$\hat\psi \le 0.1$. The correction does not restore continuity with the no-transport branch
\eqref{eq:notransport}, but it reduces the jump at the tolerance from the whole discharge to about
20\%. The jump occurs only at transonic interfaces with a large jump between the cells, such as
the first time steps of a dam break.

\emph{The no-transport branch.} For this reason the branch \eqref{eq:notransport} is used for
$\hat\psi < 10^{-8}$ by choice, rather than as the limit of the coupled linearised problem: as
$\hat\psi \to 0$ the latter tends to the linearised fixed-bed system, which differs from the nonlinear
base problem by $O(|\Delta\Q|^2)$ in smooth flows and misses the sonic state at transonic
interfaces. Using the linearised branch also for $\hat\psi = 0$ changes the erosion of the bump with
the closure \eqref{eq:mpm} by less than $10^{-7}$~m, but increases the error of a fixed-bed dam break
($h = 1$ and $0.15$~m at rest on a flat bed, $x \in [-15, 15]$~m, $t = 2$~s, $M = 200$, first order)
by 25\%.

\section{Preservation of the lake at rest}\label{app:wb}
\emph{First order.} Consider wet data at rest with a flat free surface, $u_L = u_R = 0$ and
$h_L + z_{b,L} = h_R + z_{b,R} = \eta$. The reconstruction \eqref{eq:hr} gives
$\tilde h_L = \tilde h_R = \eta - z_{int} > 0$ and $\tilde u_L = \tilde u_R = 0$, hence the
base problem is trivial and $\hat{\mathbf{U}} = (\eta - z_{int}, 0)$. For closures with $q_b = 0$
and $\psi = 0$ at rest, such as \eqref{eq:grass}, the intermediate state is
\eqref{eq:notransport}, $\Q^* = (\eta - z_{int}, 0, z_{int})$. The mass and sediment components
of \eqref{eq:fluct_final} vanish, and the momentum component of $\mathbf{D}^-_{\ip}$ is
\begin{equation}\label{eq:cproperty}
\frac{g}{2}\left(h^{*2} - h_L^2\right) + g\,\frac{h_L + h^*}{2}\left(z_{int} - z_{b,L}\right)
= \frac{g}{2}\left(h_L + h^*\right)\left(h^* + z_{int} - h_L - z_{b,L}\right) = 0 \,,
\end{equation}
since $h^* + z_{int} = h_L + z_{b,L} = \eta$. The same holds for $\mathbf{D}^+_{\ip}$, so that
the lake at rest is preserved exactly for any bed step. More generally,
$\mathbf{D}(\Q_A \to \Q_B) = \mathbf{0}$ for any two states at rest with the same free-surface
elevation, as follows from \eqref{eq:fluxform} with the same factorisation.

\emph{Second order.} For data at rest with a flat free surface, the differences of $h$ and
$z_b$ between neighbouring cells are equal and opposite. The weights in \eqref{eq:aeno} depend
only on the ratio of the absolute values of the one-sided differences, and are therefore the
same for the two variables: $\boldsymbol{\Delta}_{h,i} = -\boldsymbol{\Delta}_{z_b,i}$,
the reconstructed free surface is flat, and the slope of $q$ vanishes. The boundary
extrapolated values are therefore states at rest with the same free-surface elevation, the
fluctuation in \eqref{eq:evolved} vanishes and $\overline{\Q}_i^{L,R} = \Q_i^{L,R}$. The
interface data are again a lake at rest, so that $\mathbf{D}^\pm = \mathbf{0}$ by the first-order
result, and $\mathbf{D}^{int}_i = \mathbf{0}$.

\section{Test cases}\label{app:tests}
\setcounter{table}{0}
The test cases of Sections~\ref{sec:burgers} and~\ref{sec:results} are defined in
Table~\ref{tab:tests}.

\begin{table}[tbp]
\centering
\caption{Test cases (SI units). For the SWEX model the initial data are $(h, q, z_b)$ unless
stated otherwise; $T$ is the final time; $\psi$ and $Fr$ are the ranges taken in the computed
solutions.}
\label{tab:tests}
\footnotesize
\begin{tabularx}{\textwidth}{@{}>{\raggedright\arraybackslash}p{2.3cm}>{\raggedright\arraybackslash}p{1.5cm}X>{\raggedright\arraybackslash}p{3.0cm}>{\raggedright\arraybackslash}p{2.2cm}@{}}
\hline
Test (used in) & Domain, $T$ & Initial data & Closure & $\psi$, $Fr$ \\
\hline
Perturbed Burgers \eqref{eq:pburgers} (Fig.~\ref{fig:burgers_rp}) & $[0, 1]$, $0.3$; (a) $0.4$,
(f) $0.2$ & $(u_L, u_R)$ for $x \lessgtr 0.5$: (a) $(1, 0.1)$, (b) $(0.5, -1)$, (c) $(0.5, -0.5)$,
(d) $(0.1, 1)$, (e) $(-0.5, 1)$, (f) $(0.3, -0.29)$ & $\varepsilon = 0.1$; (f) $\varepsilon = -0.2$ & -- \\
\hline
\citet{Zhu_Dodd_2018} (Tab.~\ref{tab:conservation}, Figs.~\ref{fig:rp}e,f, \ref{fig:zd2018}) &
$[-2, 2]$, $0.3193$ & $(1, 0, 0)$ for $x \le 0$, $(0.1, 0, -0.2)$ for $x > 0$ &
\eqref{eq:grass}, $A_g = 0.01/g$, $m = 3$ & $\psi \le 0.10$, $Fr \le 1.8$ \\
Dam break (Tab.~\ref{tab:conservation}) & $[0, 20]$, $0.6$ & $(10, 0, 0)$ for $x \le 10$,
$(0.9, 0, 0)$ for $x > 10$ & \eqref{eq:grass}, $A_g = 0.01$, $m = 3$ & $\psi \le 0.5$,
$Fr \le 1.3$ \\
\citet{Berthon2012} (Tab.~\ref{tab:berthon}) & $[0, 7]$, $7$ & exact solution
$u = [(\alpha x + \beta)/A_g]^{1/3}$, $q = 1$, $h = q/u$,
$z_b = 1 - (u^3 + 2gq)/(2gu) - \alpha t$, $\alpha = \beta = 0.005$; three-point Gauss cell
averages; two ghost cells per side set to the exact solution & \eqref{eq:grass}, $A_g = 0.005$,
$m = 3$ & $0.015 \le \psi \le 0.12$, $0.32 \le Fr \le 0.90$ \\
Small hump (Fig.~\ref{fig:hump}) & $[-10, 10]$, $6$ & $z_b = 10^{-5}\exp(-x^2)$; steady
fixed-bed flow with $q = Fr\,g^{1/2}$ and $h = 1$ at the downstream ($Fr < 1$) or upstream
($Fr > 1$) boundary; $Fr = 0.9$, $0.99$, $1.01$, $1.2$ & $q_b = A_g(u - u_c)_+^{3/2}$, $A_g = 0.01$, $u_c = u_0 - [2\psi h_0/(3A_g)]^2$ with $\psi = 10^{-2}$, $u_0$, $h_0$ undisturbed & $\psi = 10^{-2}$ in the undisturbed flow \\
\citet{murillo:2010} (Fig.~\ref{fig:rp}a,b) & $[-15, 15]$, $2$ & $(2, 0.5, 3)$ for $x < 0$,
$(2, 4.34297, 2.84751)$ for $x > 0$ & \eqref{eq:grass}, $A_g = 0.01$, $m = 3$ &
$9.4\times10^{-4} \le \psi \le 0.071$, $Fr \le 0.49$ \\
\citet{Zhu_Dodd_2019} (Fig.~\ref{fig:rp}c,d) & $[-1.1, 4]$, $0.3193$ & $(h, u, z_b) =
(1, 2.5\,g^{1/2}, 0)$ for $x \le 0$, $(0.1, 0, 0)$ for $x > 0$ & \eqref{eq:grass},
$A_g = 0.01/g$, $m = 3$ & $\psi \le 0.19$, $Fr \le 2.5$ \\
Transcritical dam break (Fig.~\ref{fig:transcritical}) & $[0, 20]$, $2$ & $(1, 0, 0)$ for
$x \le 10$, $(0.1, 0, 0)$ for $x > 10$ & \eqref{eq:grass}, $A_g = 10^{-4}$, $m = 3$ &
$\psi \le 4.2\times10^{-3}$, $Fr \le 1.19$ \\
Bump (Fig.~\ref{fig:sill}) & $[0, 25]$, $120$ & steady fixed-bed flow with $q = 1.53$
over $z_b = 0.2 - 0.05\,(x - 10)^2$ for $8 < x < 12$, critical at the crest; $q$ imposed upstream, zero-gradient extrapolation downstream & \eqref{eq:mpm}, $d = 0.02$, $s = 2.65$, $\theta_c = 0.047$,
$n' = d^{1/6}/21.1$, $p = 0$ & $\psi \le 0.035$ ($\psi = 0$ where $\theta < \theta_c$),
$Fr \le 1.89$ \\
Bump, Grass closure (Section~\ref{sec:results_sill}) & $[0, 25]$, $300$ & as above & \eqref{eq:grass},
$A_g = 10^{-4}$, $m = 3$ & $7\times10^{-4} \le \psi \le 0.01$ at $t = 0$, $Fr \le 1.89$ \\
\hline
Rotated steady flow, 2D (Fig.~\ref{fig:efficiency}) & $[0, 5]^2$, $3.5$ & solution of
\citet{Berthon2012} (above) along the direction at $30^\circ$ to the $x$ axis; exact solution in the
ghost cells & \eqref{eq:grass2d}, $A_g = 0.005$, $m = 3$ & $0.015 \le \psi \le 0.11$,
$Fr \le 0.89$ \\
Conical dune, 2D (Fig.~\ref{fig:dune}) & $[0, 1000]^2$, $100$~h & $z_b = 0.1 + \sin^2[\pi(x - 300)/200]
\sin^2[\pi(y - 400)/200]$ in $[300, 500] \times [400, 600]$, $z_b = 0.1$ elsewhere; steady fixed-bed
flow with $q_x = 10$ imposed upstream and $h + z_b = 10.1$ at the outflow; walls at $y = 0, 1000$ &
\eqref{eq:grass2d}, $A_g = 0.00167$, $m = 3$ & $\psi \simeq 5\times10^{-4}$, $Fr \simeq 0.1$ \\
\hline
\end{tabularx}
\end{table}

\clearpage
\section*{\raggedright Declaration of generative AI and AI-assisted technologies in the manuscript preparation process}
During the preparation of this work the author used Claude Code (Anthropic,
Claude Opus 5.5) to draft, edit and check the text and the references, and to
assist in developing the computer codes, starting from the author's existing
codes. After using this tool, the author reviewed and edited the content as needed and
takes full responsibility for the content of the published article.

\bibliographystyle{abbrvnat}
\bibliography{refs}

\end{document}